\documentclass{article}
\usepackage{arxiv}
\usepackage[utf8]{inputenc} % allow utf-8 input
\usepackage[T1]{fontenc}    % use 8-bit T1 fonts
\usepackage{hyperref}       % hyperlinks
\usepackage{url}            % simple URL typesetting
\usepackage{booktabs}       % professional-quality tables
\usepackage{amsfonts}       % blackboard math symbols
\usepackage{nicefrac}       % compact symbols for 1/2, etc.
\usepackage{microtype}      % microtypography
\usepackage{lipsum}
\usepackage{tikz}
\usepackage{graphicx}
\usepackage{siunitx} %% MY
\usepackage{amsmath, amssymb} %% MYY
\usepackage{dsfont} %% MY
\usepackage{adjustbox} %% MY
\usepackage{subfiles} %% MY
\usepackage{tabularx} %%MY
\usepackage{chemformula} %%MY
\usepackage{natbib}
\usepackage{ulem}
\graphicspath{ {./images/} }

\title{Stochastic analysis of spatio-temporal proximity in particle beams at ultra-high dose rate irradiation and interplay with radiation chemistry scales}

\author{
 Lorenzo Castelli \\
  Department of Physics, Department of Physics, University of Trento, 38121 Trento, Italy\\
  Trento Institute for Fundamental Physics and Application, TIFPA, 38123 Povo, Italy\\
  Istituto Nanoscienze -- CNR, Lab NEST-SNS, Piazza San Silvestro 12, 56127 Pisa Italy \\
  \texttt{lorenzo.castelli-1@unitn.it} \\
   \And
 Daniele Micheletti \\
  University of California, Irvine, US, US\\
  \texttt{dmichele@uci.edu} \\
   \And
 Igor Bodrenko \\
  Department of Physics, Department of Physics, Università di Cagliari,  09042 Monserrato, Italy,  09042 Monserrato, Italy\\
  Istituto Nanoscienze -- CNR, Lab NEST-SNS, Piazza San Silvestro 12, 56127 Pisa Italy \\
  \texttt{igor.bodrenko@dsf.unica.it} \\
   \And
 Daria Boscolo \\
  Biophysics Division, GSI Helmholtzzentrum für Schwerionenforschung GmbH, 64291 Darmstadt, Germany\\
  \texttt{D.Boscolo@gsi.de} \\
  \And
 Emanuele Scifoni \\
  Trento Institute for Fundamental Physics and Application, TIFPA, 38123 Povo, Italy\\
  \texttt{emanuele.scifoni@tifpa.infn.it} \\
  \And
 Valentina Tozzini \\
  Istituto Nanoscienze -- CNR, Lab NEST-SNS, Piazza San Silvestro 12, 56127 Pisa Italy \\
  INFN, sezione Pisa, Largo Bruno Pontecorvo, 56127 Pisa Italy\\
  \texttt{valentina.tozzini@nano.cnr.it} \\
}
\begin{document}
\maketitle
\begin{abstract}
{\it Objective.} Several hypotheses for the effects of ultra-high dose rate (UHDR) irradiation require multiple particle tracks to contribute to the same region within the lifetime of the relevant chemical species, yet models assume this proximity rather than evaluate it. We quantify track proximity as a function of beam time structure and radiation quality. {\it Approach.} We represent track arrivals using a Poisson random measure whose intensity reflects the full delivery sequence, including its macro- and micro-pulse structure. Using a spatio-temporal kernel to define proximity, we derive closed-form expressions for the average number of neighbours and the probability of isolation for representative UHDR deliveries. We then combine these statistics with chemical tracks of electrons, protons, helium and carbon ions in a cell-like medium, simulated with the TRAX-CHEM Monte Carlo code and its ordinary differential equation extension. {\it Results.} In the heterogeneous chemical stage, overlap is limited to low linear energy transfer (LET) pulses that deliver roughly one gray within the lifetime of primary radicals, and only electron pulses bring neighbouring tracks into the dense core. In the subsequent stage, every UHDR delivery leads to multiple-track overlap, governed by the dose per pulse in pulsed beams and by the average dose rate in QC beams, until track products blend into a homogeneous background at about 10 milliseconds. Proximity is necessary but not sufficient for intertrack chemistry. {\it Significance.} These results suggest that intertrack interactions in the heterogeneous stage are possible only for electrons or laser-driven low-LET irradiation, whereas cumulative track effects are possible under all UHDR conditions. The extent to which multiple tracks affect the chemistry, however, is mediated by the biological medium, which remains poorly characterised. The framework provides a quantitative basis for testing the assumptions of multi-track models.
\end{abstract}
%------------------------------------------------
% keywords can be removed
\section{Introduction}
The chemical and biological cascade of events following irradiations in ultra-high dose rate (UHDR) conditions is the subject of intensive studies in recent times, aimed at unraveling the determinants of a promising observed effect for radiotherapeutic applications, that is, the sparing of normal tissues at the same tumor inactivation efficacy, called the FLASH effect. 
This naming stems from the extremely short administration times (in the range of milliseconds) of a given radiation quantity, achieved through the high average dose rate (typically $\langle \dot D\rangle \gtrsim \SI{40}{\gray/\second}$), and the sparing appearance when the dose overcomes a threshold (typically found around ${4-10}$ Gy)~\cite{favaudon_ultrahigh_2014,montay-gruel_irradiation_2017,vozenin_advantage_2019,bourhis_treatment_2019}. 
Although this effect is being increasingly reported across a broad range of preclinical models, beam types, and irradiation conditions\cite{editorial24,rev23,furini26,DELDEBBIO2025100961,sarogni26,dorsi26,GIANNINI26,FUENTES26,PILLAI26}, and several efforts towards clinical translation has already started ~\cite{bourhis_treatment_2019,ursino23}, its biological and physico-chemical origins remain unclear. Several potential mechanisms are currently under investigation, including early intertrack effects~\cite{ramosmendez_let_dependent_2020, dkondo_integrated_2023,derksen_method_2023, Castelli2025}, organic radical recombination~\cite{battestini_multiscale_2025, wardman_radiotherapy_2020, labarbe_physicochemical_2020,zou_phenomenological_2022}, radiolytic oxygen depletion~\cite{pratx_computational_2019, petersson_quantitative_2020, boscolo2021may}, differential radical diffusivity to sensitive DNA loci~\cite{BODRENKO26,TOZZINI26,abolfath_stochastic_2023} and modulation of the inflammatory and immune resoponse~\cite{cucinotta_effects_2023}. 

Cumulative effects from the close proximity of tracks in a given timeframe, happening in UHDR, are often brought into play as possible determinants of the observed phenomenology. Within the (bio)chemical stages of the event cascade, two of the hypotheses mentioned above can be grounded in proximity, and it is important to consider the distinction between them. The first is intertrack radical interaction, which takes place in the heterogeneous chemical stage, when primary water radicals generated by radiolysis from one track can react with those from a neighbouring track before their distribution has had time to relax~\cite{ramosmendez_let_dependent_2020,shin_investigation_2024,Castelli2025,derksen_method_2023}.
The second is organic radical recombination, occurring in the subsequent homogeneous chemical and biochemical stage, where the chemistry is dominated by carbon-centred radicals, oxygen, peroxyl radicals, and antioxidants~\cite{labarbe_physicochemical_2020,espinosa_radical_2022,zou_phenomenological_2022,battestini_across_2023, battestini_multiscale_2025,wardman_radiotherapy_2020}. These two mechanisms involve different chemical species and operate on broadly different timescales: intertrack interactions occur within microseconds, whereas organic radical recombination occurs from microseconds to seconds. In both cases, however, their occurrence requires that multiple tracks contribute to the same local region during the lifetime of the species governing the relevant stage.

The intertrack primary radical interaction has been investigated mainly using Monte Carlo track-structure codes (MCTS) through different approaches.
In the first one, all tracks are delivered instantaneously~\cite{alanazi_computer_2021,derksen_method_2023,thompson_investigating_2023} 
corresponding to a formally infinite dose rate, and therefore returning the largest effect compatible with a given dose, 
but leaving out the (radiation quality-dependent) temporal structure of the beam. 
Therefore, the effects reported under these assumptions, such as the reduction of hydroxyl radical yields with increasing dose, enhanced fluence with consequent closer tracks in space, must be taken with caution~\cite{derksen_method_2023}.

The temporal structure of radiation pulses is treated in later studies. A first set introduces the primary distribution within the macropulse\cite{lai_modeling_2021}, with a \SI{1}{\micro\second} width at $10^{6}$--$10^{8}\,\si{\gray/\second}$ for electrons generated by linear accelerators, or \SI{50}{\centi\gray} square pulses of $1\,\si{\nano\second}$ and $1$--\SI{10}{\micro\second}, with dose rates up to $5\times10^{8}\,\si{\gray/\second}$ as in laser-driven irradiation,  or for protons\cite{ramosmendez_let_dependent_2020}. These works account for the full contribution of the heterogeneous chemistry stage under realistic, though extreme, dose-rate conditions, and both point to a stronger effect at low LET (Linear Energy Transfer). This can be attributed to the fluence being orders of magnitude higher—and thus to a much larger number of tracks occurring in close proximity—required to deliver the same dose compared with the high-LET scenario. More recently, approaches encompass the entire irradiation process: either relying exclusively on step-by-step techniques~\cite{weishaar_step-by-step_2027} with a time limit of about ms, or combining different methodologies with MC methods~\cite{dkondo_integrated_2023, shin_investigation_2024, dkondo_effect_2025, sun_dependence_2026, molina-hernandez_advancements_2025} to cover the full irradiation time. These studies highlight the importance of interplay between build-up chemistry in previous pulses/irradiation and evolution in subsequent ones.

A third approach fixes the geometry instead of the dose by placing pairs of particles at controlled spatial and temporal separations~\cite{kreipl_interaction_2009, Castelli2025}, and recovers the expected trend of a larger effect when the tracks are close in space and time, with the interaction becoming negligible beyond about a micrometre, yet persisting up to microsecond separations. 
An alternative approach models the pulse analytically by tracking the evolution of a single effective species with a reaction--diffusion parametric partial differential equation (PDE)~\cite{baikalov_intertrack_2023}, with parameters fitted against MC simulations. A similar approach assumes instantaneous delivery, framing the heterogeneous stage as a stochastic geometry problem where individual track dimensions are determined via MC simulations~\cite{thompson_investigating_2023}, and directly estimates the doses at which proton track overlap becomes significant across various LET values.

The organic radical recombination mechanism was first addressed by describing the evolution of relevant species via coupled Ordinary Differential Equations (ODEs) with a constant electron dose rate as a source term~\cite{labarbe_physicochemical_2020}. This approach assumes constant chemical yield, neglecting time structure and possible intertrack interaction, and spatial homogeneity, disregarding track local structure.  
Both points were later corrected by introducing into the description the beam time structure ~\cite{espinosa_radical_2022}, and the spatial heterogeneity by partitioning the target into discrete domains and solving a reduced chemical network within each ~\cite{battestini_across_2023,battestini_multiscale_2025}. Nonetheless, the models retain the assumption that the chemical distribution of tracks evolves independently until \SI{1}{\micro\second}. 
More in general, simulating a biochemical environment within this temporal frame is complex due to the vast network of molecules, their inhomogeneous distributions, and significant inconsistencies in the literature. Because reported concentrations and reaction rates often vary by orders of magnitude~\cite{wardman_approaches_2022, camazzola_including_2025, battestini_multiscale_2025, dkondo_effect_2025}, these chemical systems are difficult to quantify. Ultimately, reactions in these solutions rely heavily on parameters like oxygen levels, antioxidant concentrations, and medium acidity level (pH).

The aim of this work is to extend the analytical approach attempted in \cite{thompson_investigating_2023} for the heterogeneous stage, to include general irradiation conditions, time structure, and multiple track interaction beyond heterogeneous chemistry, in order to have an explicit and -- as far as possible -- analytical evaluation of the proximity probability for different particle types and LET and as a function of time dynamics parameters of irradiation within UHDR ranges. 
On one side, such a direct evaluation as a function of irradiation parameters and radiation quality allows us to test the solidity of the assumption used in the various modeling approaches, by confronting them with the realistic spatiotemporal proximity conditions of actual irradiation setups. On the other hand, it enables us to evaluate the impact that possible cumulative track effects due to UHDR can have on different stages along the radiobiological cascade, as well as in substantially different contexts such as the study of detector responses.

We model track arrivals on the target as a Poisson random measure (PRM) over the target, with intensity $\lambda(t)$ taken directly from the delivery sequence, thereby preserving the full structure of the irradiation sequence.  Proximity is then defined via an interaction kernel that depends on the spatiotemporal separation between pairs of arrivals. The kernel-based framework is presented in the Methods, together with closed-form expressions for the expected number of neighbours, the probability of isolation, and the corresponding counting statistics. By evaluating these quantities at the characteristic scales of each delivery stage, we determine the effective spatiotemporal proximity scale and hence quantify the impact of track interactions.
%
%
%
%---------------------------------------------------
\section{Methods }
%----------------------------------------------------
In this section, we first define the temporal parameters of the beam, then model the track arrivals as a PRM, and
finally define track proximity as purely geometric closeness in space and time, distinct from any chemical or
biological effect. 
\subsection{Beam parameters definition}
\begin{figure}[h]
    \centering
    \begin{tikzpicture}
        % 1. Include the image scaled to full text width inside a node
        \node[anchor=south west, inner sep=0] (image) at (0,0) {\includegraphics[width=0.5\textwidth]{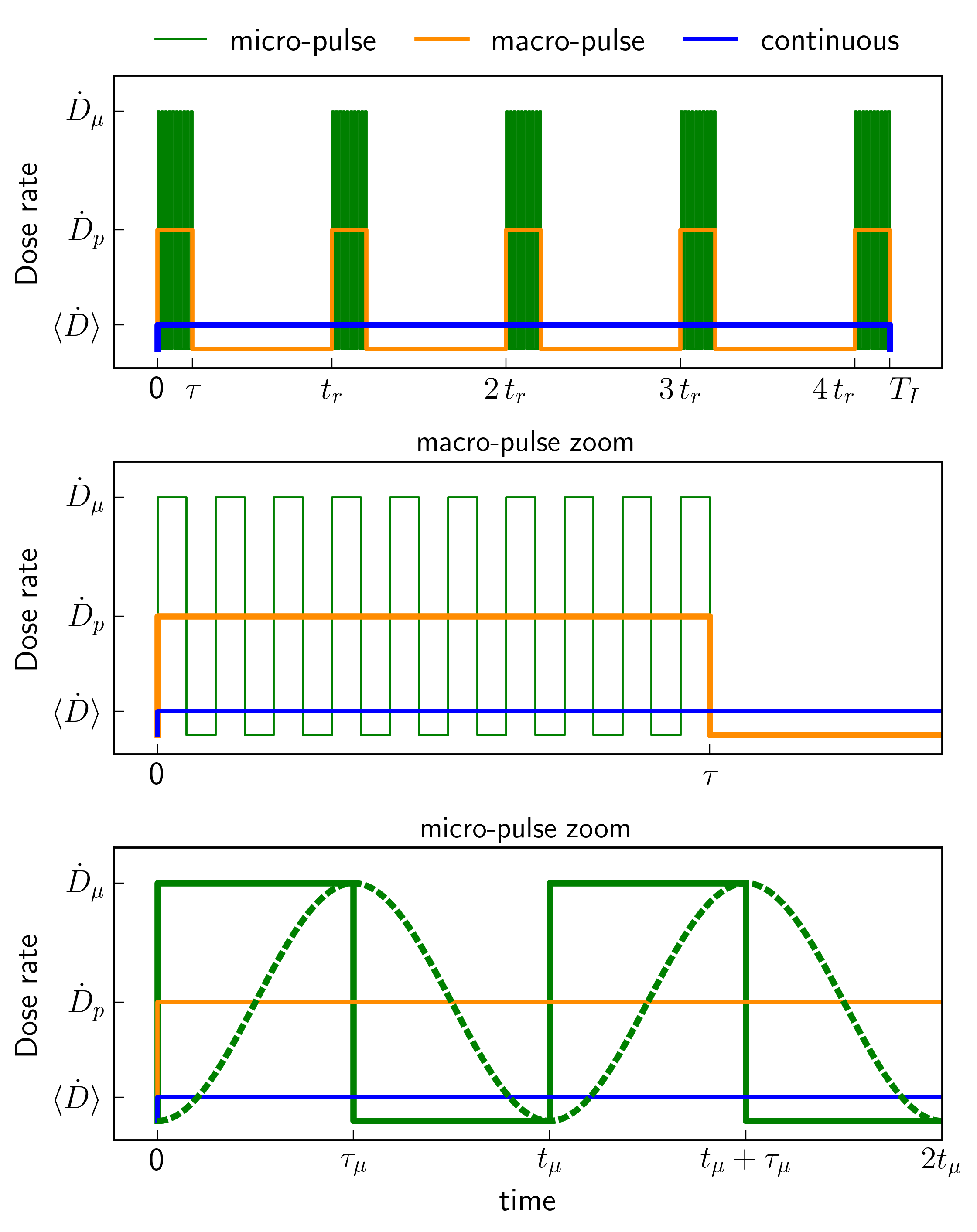}};
        % 2. Create a relative coordinate system (from (0,0) bottom-left to (1,1) top-right)
        \begin{scope}[x={(image.south east)}, y={(image.north west)}]
            % Subfigure (a): Top full-width panel
            % Adjust (0.02, 0.93) if you want to shift it slightly
            \node[anchor=north west, font=\bfseries] at (0.02, 0.98) {(a)};
            % Subfigure (b): Bottom-left panel (macro-pulse zoom)
            \node[anchor=north west, font=\bfseries] at (0.02, 0.67) {(b)};
            % Subfigure (c): Bottom-right panel (micro-pulse zoom)
            \node[anchor=north west, font=\bfseries] at (0.02, 0.36) {(c)};
        \end{scope}
    \end{tikzpicture}
    \caption{Temporal structure of the radiation beam. {\bf(a)} Global structure, showing continuous, macro-pulse, and micro-pulse structures. The instantaneous dose rate $\dot D_\mu$ and its average in the pulse $\dot D_p$ are indicated. $\tau$ and $t_r$ are not to scale. 
    {\bf(b)} Zoom of the macropulse temporal profile. {\bf(c)} Magnified view of the micro-pulse temporal profile, with a sinusoidal RF DC$ = 0.5$ profile superimposed as a dashed line.}
    \label{fig:beamstructure}
\end{figure}

%-------------------------------------------
The average dose rate (ADR $=\langle \dot{D} \rangle$) alone is insufficient to fully characterize irradiation conditions since the same value of $\langle \dot{D} \rangle$ can be realized through distinct temporal beam structures, either quasi-continuous (QC) or pulsed ~\cite{Romano22,Farr22,Darafsheh20, grilj_average_2025}.  
In addition, an intrinsic radiofrequency (RF) modulation introduced by the acceleration system produces a train of sub-nanosecond particle bunches, or micro-pulses with duration $\tau_{\mu}$ and period $t_{\mu}=1/f_{\mathrm{RF}}$, with $f_{\mathrm{RF}}$ denoting the frequency of the RF, typically on the picosecond-to-nanosecond time scale~\citep{Farr22}, over which the pulse macrostructure can be superimposed (in linear accelerators). (Macro)pulses have duration $\tau_p$ (typically microseconds), separated by a repetition period $t_r$ (typically on the order of milliseconds), with pulse repetition frequency $PRF = 1/t_r$ in the range of tens or thousands of Hz (see Fig.~\ref{fig:beamstructure}).
Denoting by $D$ the total delivered dose, $n_p$ the number of (macro-)pulses, $T_I = t_r(n_p-1)+\tau_p$ the total irradiation time, $DPP = D/n_p$ is the dose delivered per pulse, leading to the following relationships
%----------------------------------
\begin{equation}
\dot{D}_p = \frac{DPP}{\tau_p} = \frac{T_I}{n_p\,\tau_p}\,\langle \dot{D} \rangle \;
\label{eq:intra-pulse-rate}
\end{equation}
% \approx\; \frac{n_p-1}{n_p}\frac{t_r}{\tau_p}\,\langle \dot{D} \rangle\;
%
% \approx\; \frac{t_r}{\tau_p}\,\langle \dot{D} \rangle,
% \label{eq:intra-pulse-rate}
% \end{equation}
%----------------------------------
where the intra-pulse dose rate $\dot{D}_p$ is defined as the average over the RF oscillations within the pulse~\cite{Farr22}\footnote{If $t_r \gg \tau_p$, which is typically the case, then $T_I \approx t_r (n_p -1)$, whereas if $n_p \gg 1$ the convention $T_I \approx n_p t_r$ has a relative error of order $\sim 1/n_p$.} 
Looking at the micro-structure level, if $n_{\mu}=\tau_{p}/t_{\mu}$ is the number of RF micro pulses
within a macro-pulse, the dose per bunch is approximately $DPP/n_{\mu}$ and the instantaneous dose rate is $\dot{D}_{\mu}  = DPP/(n_{\mu}\tau_{\mu})$.

Representative irradiation conditions and parameter ranges from literature experiments relevant to FLASH research are summarized in Table~\ref{tab:table_param}, and a schematic overview of the typical temporal hierarchy of the beam is depicted in Figure~\ref{fig:beamstructure}.

%
%===============================================
\begin{table}
\centering
\caption{Representative ranges of beam parameters reported in the literature for UHDR irradiations dedicated to FLASH mechanistic studies. Values summarize typical operating regimes across accelerator technologies rather than individual experiments. %\lore{ho messo dei range realistici che non per forza corrispondono all'inversione delle formule per valori estremali (tipo ADR = 300 con PRF = 10 darebbe DPP = 30 Gy che non è realistico)}
}
\label{tab:table_param}
\setlength{\tabcolsep}{4pt}
\begin{tabular}{llccccccc}
\toprule
 & &
\textbf{Energy} &
\textbf{LET} &
$\boldsymbol{\langle \dot{D} \rangle \approx \mathrm{DPP}/t_r}$ &
$\boldsymbol{\dot{D}_p = \mathrm{DPP}/\tau_p}$ &
\textbf{PRF}$\,\boldsymbol{=1/t_r}$ &
$\boldsymbol{\tau_p}$ &
\textbf{DPP} \\
 & &
[MeV] &
[keV/$\mu$m] &
[Gy/s] &
[Gy/s] &
[Hz] &
[$\mu$s] &
[Gy] \\
\midrule
e$^-$ & LA & 4--20 & 0.19--0.25 & 30--300 & $10^{5}$--$10^{7}$ & 10--1000 & 0.1--1.5 & 0.03--3 \\
X-ray & ST & 0.07--0.10\textsuperscript{a} & -- & 37--620 & $\lesssim 1.2\times10^{4}$ & C & -- & -- \\
p & IC & 68--250 & 0.39--0.98 & 40--9000\textsuperscript{b} & -- & $(2$--$11)\times10^{7}$ & -- & -- \\
p & SC & 60--230 & 0.41--1.08 & 100--200 & $(8$--$16)\times10^{3}$ & 648--1000 & 10--23 & 0.15--0.31 \\
He & ST & $\sim$146\textsuperscript{c} & $\sim$2.2 & $\sim$185 & -- & QC & -- & -- \\
C & ST & $\sim$280\textsuperscript{c} & $\sim$13.1 & $\sim$70 & -- & QC & -- & -- \\
\bottomrule
\end{tabular}

\vspace{4pt}
\begin{minipage}{\textwidth}
\footnotesize
LA: linear accelerator; ST: synchrotron; IC: isochronous cyclotron; SC: synchrocyclotron; C: continuous; QC: quasi-continuous.
LET: unrestricted stopping power in water at the given energy (ESTAR/PSTAR for electrons and protons, libdedx for helium and carbon ions).
\textsuperscript{a}Mean photon energy.
\textsuperscript{b}Upper value for a single pencil-beam spot.
\textsuperscript{c}MeV/u.
References:
e$^-$~\citep{favaudon_ultrahigh_2014, montay-gruel_irradiation_2017, vozenin_advantage_2019, schuler_experimental_2017, bourhis_treatment_2019, rahman_electron_2021, di_martino_architecture_2023};
X-ray~\citep{Romano22};
p (IC, SC)~\citep{Darafsheh20, diffenderfer_design_2020, engels_toward_2020, darafsheh_spread-out_2021, nesteruk_commissioning_2021, garcia_diez_technical_2023};
He~\citep{dokic_ultrahigh_2025, tessonnier_flash_2021};
C~\citep{tinganelli_ultra-high_2022}.
\end{minipage}
\end{table}

%--------------------------------------
\subsection{From beam parameters to Poisson random measures}
%---------------------------------------
%
To quantify how close tracks are to one another, each arrival is modelled as a point-like event within the spatiotemporal domain $E := A \times [0, T_I] \subset \mathbb{R}^2 \times \mathbb{R}^+$,
where $A = \pi R^2$ denotes the transverse irradiated area and $T_I$ the irradiation time. Each point $(x,t)\in E$ represents the transverse position and arrival time of a primary track crossing the scoring plane and an associated slab of thickness $d$ within which the LET can be treated as constant and in which tracks are assumed to traverse approximately in a perpendicular orientation.
If we expect $N$ tracks to traverse the slab, the delivered dose is proportional to the expected total energy deposited divided by the target mass, yielding the track--dose relation
%-----------------------
\begin{equation}
N \;=\; \frac{\varrho\,A}{\mathrm{LET}}\,D 
\label{eq:track-dose}
\end{equation}
%--------------------
where $\varrho$ is the medium density.  Within this framework, the dose and the dose rate are set to the prescribed values, denoted throughout as $D$ and $\dot D(t)$, and thus fix the corresponding expected number of tracks.

We model track arrivals as a spatio-temporal PRM $M(\mathrm{d}x,\mathrm{d}t)$ on $E$. In general, $M(B)$, where $B\subseteq E$ is the random integer counting the number of tracks whose event $(x,t)$ falls in $B$. The PRM assumption means that $M(B)\sim\mathrm{Poisson}\!\left(\nu(B)\right)$ for every $B$; hence all first-order statistics of the arrival process are encoded in the deterministic mean measure $\nu(B)=\mathbb{E}[M(B)]$.
Under spatially uniform irradiation~\footnote{A spatially non-uniform beam profile, such as a transverse 2D Gaussian distribution, could be modelled by substituting a position-dependent density for $\lambda(t)/A$. We nevertheless assume uniform irradiation throughout as the standard idealisation at the relevant spatial scales, given the typical experimental conditions under which the reported data were obtained and the expectation that any significant effect our analysis seeks to highlight should manifest in the bulk rather than near the boundaries.}
the mean measure, i.e.\ the expected number of tracks in the infinitesimal spatiotemporal box $\mathrm{d}x\times\mathrm{d}t$, is
%
%--------------------------------
\begin{equation}
\nu(\mathrm{d}x,\mathrm{d}t) = \frac{\lambda(t)}{A}\,\mathrm{d}x\,\mathrm{d}t \quad \quad \to \quad \quad \lambda(t) = \frac{\varrho\, A}{\mathrm{LET}}\,\dot{D}(t)
\label{eq:lambda-dose-rate}
%\label{eq:mean-measure}
\end{equation}
%--------------------------
where $\lambda(t)$ is the expected number of tracks crossing $A$ per unit time, 
and the second equation stems from consistency with the delivered dose  $\int_0^{T_I}\lambda(t)\,\mathrm{d}t = N$.
This relation links the physical beam description to the counting statistics of track arrivals: the mean measure $\nu$ fixes the Poisson property, so that by Eq.~\eqref{eq:track-dose} both the total expected track count and its Poisson fluctuations are determined by the prescribed dose and dose-rate profile.

The temporal structures of Fig.~\ref{fig:beamstructure} are encoded in $\lambda(t)$ as follows. Let
%------------------
\begin{equation}
\lambda^* = \frac{\varrho\, A}{\mathrm{LET}}\,\langle\dot{D}\rangle, \qquad
\lambda_p = \frac{T_I}{n_p\,\tau_p}\,\lambda^*, \qquad
% \lore{
\lambda_{\mu} 
 = \frac{\tau_p}{n_\mu\,\tau_\mu}\,\lambda_p %\approx \frac{t_\mu}{\tau_\mu}\,\lambda_p },
\label{eq:lambda-amplitudes}
\end{equation}
%---------------------
denote the baseline intensity as proportional to the time-averaged dose rate, the intra-pulse intensity as proportional to $\dot D_p$, and the intra-bunch intensity as proportional to $\dot D_\mu$ (same approximation as in Eq.~\ref{eq:intra-pulse-rate}), respectively. Each amplification factor is the ratio between the available time and the beam-on time at that level of the hierarchy. 
%
%---------------------------------------
We define the following profile functions
%-------------------------------
\begin{equation}
S_p(t) = \sum_{k=0}^{n_p-1} \mathds{1}_{[k t_r,\; k t_r + \tau_p]}(t), 
\qquad 
S_{\mu}(t) = \sum_{k=0}^{n_p-1}\sum_{j=0}^{n_\mu-1} \varphi\big(t-k t_r-j t_{\mu}\big),
%S_{\mu}(t) = \sum_{j\ge 0} 2\sin^{2}\!\Big(\frac{\pi\,(t-j t_{\mu})}{\tau_{\mu}}\Big) , 
\label{eq:beam-on-windows}
\end{equation}
%----------------------------
where $S_p$ is the rectangular on/off profile of the macro-pulses with value $1$ for $t \in [k  t_r, k  t_r + \tau]$ with $k \in \mathbb{N}_0$ (beam on intervals) and $0$ otherwise. $S_\mu$ is the RF bunch train (Fig.~\ref{fig:beamstructure}c), built from a single-bunch profile $\varphi$ of unit peak, full width at half maximum $\tau_\mu$ and area $\int\varphi\,\mathrm{d}t=\tau_\mu$. We consider two shapes,
\begin{equation}
\varphi_{\rm rect}(t) = \mathds{1}_{[0,\,\tau_\mu]}(t),
\qquad
\varphi_{\sin}(t) = \sin^{2}\!\Big(\frac{\pi t}{2\tau_\mu}\Big)\,\mathds{1}_{[0,\,2\tau_\mu]}(t),
\label{eq:bunch-shapes}
\end{equation}
where "sin" represents a realistic shape of the micropulse bunch and "rect" its approximation. Because the bunches are non-overlapping, the RF duty cycle $\mathrm{DC}=\tau_\mu/t_\mu$ is limited to $\mathrm{DC}\le 1$ for the rectangular case and to $\mathrm{DC}\le 1/2$ for the $\sin^2$ shape. When $\mathrm{DC}=1/2$, the $\sin^2$ lobes just meet, and within each macro-pulse $S_\mu$ becomes simply $\sin^2(\pi t/2\tau_\mu)$, corresponding to a sinusoidal RF.\footnote{Pulse width differs between the two definitions: rectangle $\tau_p = t_\mu\,(n_\mu-1) + \tau_{\mu}$, whereas for sin $\tau_p = t_\mu\,(n_\mu-1) + 2\tau_{\mu}$. This has only a minor effect because $\tau_p \gg \tau_{\mu}$, by about three orders of magnitude.}. Using these definitions, the delivery intensity profiles read
%
%--------------------------------------------------
\begin{equation}
\lambda(t)=
\begin{cases}
\lambda^*, & \text{continuous or quasi-continuous beam},\\[6pt]
\lambda_p\, S_p(t), & \text{macro-pulsed beam},\\[6pt]
%\lambda_{\mu}\, S_{\mu}(t), & \text{quasi-continuous (RF-only) beam},\quad n_p=1,\\[6pt]
\lambda_{\mu}\, S_{\mu}(t), & \text{macro + RF micro-structured beam}  .
\end{cases}
\label{eq:lambda-temporal-structures}
\end{equation}
%-----------------------------------------------
%
All three cases deliver the same total number of tracks (and thus the same total dose) over $T_I$, but their pulse structures ($n_x, \tau_x$, $x=p,\mu$) differ, yielding different values of $\lambda_p$ and $\lambda_\mu$ according to Eq.~\eqref{eq:lambda-amplitudes}. Here, QC + RF irradiation corresponds to $n_p = 1$ and $\tau_p = T_I$.
%
%
%---------------------------------------------------------------
\subsection{Track proximity, neighbour counting, and isolation probability}
%---------------------------------------------------
To formalize local track proximity, we introduce a kernel $K\big((x,t),(x',t')\big)\in[0,1]$ describing the probability that a track at $(x',t')$ is within a given spatiotemporal separation and therefore interacting. 
In this work we formalize interaction by purely geometric closeness, but the same framework accommodates the possibility of including species- and medium-specific, chemistry-informed kernels, as well as other secondary species in which diffusive ranges, reaction radii, or detector response times enter through the functional form of $K$.

Since tracks arrive independently of one another, knowing that a track is at $(x,t)$ does not change the statistics of the others: seen from any single track, the remaining tracks still form a PRM with the same mean measure $\nu$ (Appendix~\ref{app:prm}). The number of its neighbours, each track at $(x',t')$ being a neighbour with probability $K\big((x,t),(x',t')\big)$, is therefore Poisson distributed with mean
%
%---------------------------------
\begin{equation}
\mu(x,t) = \int_E K\big((x,t),(x',t')\big)\,\nu(\mathrm{d}x',\mathrm{d}t'),
\label{eq:mu-general}
\end{equation}
%-------------------------------
and the isolation probability of the reference track, i.e., the probability that it has no neighbour, is the Poisson void probability
\begin{equation}
P_{\mathrm{iso}}(x,t) = \exp\{-\mu(x,t)\},
\label{eq:isolation-probability}
\end{equation}
with complementary proximity probability $1-P_{\mathrm{iso}}(x,t)$. Both expressions hold for any kernel $K\in[0,1]$ and make explicit that the beam temporal structure enters proximity statistics through the temporal intensity $\lambda(t)$. Therefore, two irradiation schemes with the 
same $\langle\dot D\rangle$ may yield different proximity probabilities.

%-----------------------------------
Since track arrivals are inhomogeneous in time, the expected value of any time-dependent observable $Q(t)$ for a randomly selected track is weighted by the temporal intensity, or equivalently by the dose rate $\dot D(t)\propto\lambda(t)$: 
%------------------------------------------------
\begin{equation}
\langle Q \rangle = \frac{\int_0^{T_I} \lambda(t)\, Q(t)\,\mathrm{d}t}{\int_0^{T_I} \lambda(t)\,\mathrm{d}t}.
\label{eq:qmean}
\end{equation}
%
%----------------------
\subsection{Threshold kernel}
%----------------------
%The simplest choice is the threshold kernel
The pure geometric threshold kernel is
%-----------------------
\begin{equation}
K\big((x,t),(x',t')\big) = \mathds{1}_{\{|x'-x|\le \Delta_R\}}\,\mathds{1}_{\{|t'-t|\le \Delta_T\}},
\label{eq:threshold-kernel}
\end{equation}
%---------------------
under which two tracks are neighbors when %if and only if 
they fall within the spatial proximity radius $\Delta_R$ and the temporal proximity window $\Delta_T$, which define the typical resolution space-time scales of the problem. 
Substituting Eq.~\eqref{eq:threshold-kernel} into Eq.~\eqref{eq:mu-general}, the mean factorizes into a spatial and a temporal contribution. 
Under spatially uniform irradiation, a disc of radius $\Delta_R$ contains the same expected number of tracks wherever it is centred, so the dependence on $x$ drops: neglecting boundary effects at the edge of the irradiation field (accurate for $\Delta_R \ll R$), the spatial integral yields the area fraction $\pi\Delta_R^2/A = \Delta_R^2/R^2$, and
%---------------------------------
\begin{equation}
\mu(x,t) = \frac{\Delta_R^2}{R^2} \int_0^{T_I} \mathds{1}_{\{|t'-t|\le \Delta_T\}}\, \lambda(t')\,\mathrm{d}t' =: \frac{\Delta_R^2}{R^2}\, N_{\Delta}(t),
\label{eq:mu-threshold}
\end{equation}
%--------------------------------
where $N_{\Delta}(t)$ is the expected number of tracks delivered within the temporal proximity window around $t$, irrespective of their spatial position.

Averaging $N_{\Delta}(t)$ over time according to Eq.~\eqref{eq:qmean} for the intensity profiles in Eq.~\eqref{eq:lambda-temporal-structures}, the mean number of temporal neighbours is 
%
%----------------
\begin{equation}
\langle N_{\Delta} \rangle =
\begin{cases}
\displaystyle \frac{\lambda^*}{T_I}\left(2\Delta_T T_I - \Delta_T^2\right), & \text{continuous or quasi-continuous beam},\\[10pt]
\displaystyle \left(\frac{T_I}{n_p\tau_p}\right)^{2} \frac{\lambda^*}{T_I}\, \mathbb{I}_{p}(\Delta_T), & \text{macro-pulsed beam},\\[12pt]
\displaystyle \left(\frac{T_I}{n_p n_\mu\tau_{\mu}}\right)^{2} \frac{\lambda^*}{T_I}\, \mathbb{I}_{\mu}(\Delta_T), & \text{macro + RF micro-structured beam},
\end{cases}
\label{eq:mean-temporal-count}
\end{equation}
%---------------------------------
valid for $T_I\ge 2\Delta_T$, where $\mathbb{I}_{p}$ and $\mathbb{I}_{\mu}$ are the autocorrelation integrals  of the macro-pulse indicator $S_p$ and of the composed profile $S_{\mu}$, respectively, so that the last case contains the macro- and micro-structures jointly~\footnote{A sinusoidal RF as in Fig.~\ref{fig:beamstructure} corresponds to the $\sin^2$ profile at $\mathrm{DC}=1/2$, i.e.\ $t_\mu=2\tau_\mu$.}. Their derivation and explicit forms are given in Appendix~\ref{app:overlap}. The first case exhibits the generic structure: a bulk term $2\Delta_T\lambda^*$ and a boundary correction $-\Delta_T^2\lambda^*/T_I$ from proximity windows truncated at the start and end of the irradiation. 

Time-averaged isolation probability follows from Eqs.~\eqref{eq:isolation-probability} and~\eqref{eq:qmean}:
\begin{equation}
\langle P_{\mathrm{iso}} \rangle = \frac{1}{\lambda^* T_I} \int_0^{T_I} \lambda(t)\, \exp\!\Big\{-\frac{\Delta_R^2}{R^2}\, N_{\Delta}(t)\Big\}\,\mathrm{d}t,
\label{eq:avg-isolation}
\end{equation}
which, for a continuous beam, evaluates in closed form, with $C=\lambda^*\Delta_R^2/R^2$, to
\begin{equation}
\langle P_{\mathrm{iso}} \rangle = \frac{(T_I-2\Delta_T)\,e^{-2C\Delta_T}}{T_I} + \frac{2}{T_I C}\,e^{-C\Delta_T}\big(1-e^{-C\Delta_T}\big),
\label{eq:avg-isolation-continuous}
\end{equation}
again for $T_I\ge 2\Delta_T$; the corresponding expressions for pulsed and micro-structured beams are derived in Appendix~\ref{app:overlap}.

Figs. \ref{fig:fromRtoII}–\ref{fig:app_conmu} in the Appendix present representative plots of the $I_\mu$ integrals, illustrating their parametric dependence on $\tau_p$ and $\tau_\mu$ aside the direct dependence on $\Delta_T$. While the former depend on the irradiation setup and dynamics, $\Delta_T$ encapsulates the very nature of the process we are considering (e.g., inter-track effects or recombination or other biochemical processes). Consequently, the significance of track interactions is governed by the interplay among these timescales, as discussed in detail in the Results section.
%
% %
\subsection{Simulation setup for track evolution}
\label{sec:Mtrackstruct}
To define reference values for the average spatial extent and chemical composition of tracks, we first employ the step-by-step Monte Carlo (MC) track structure code TRAX-CHEM~\cite{TRAXCHEM}. We consider four different exemplary radiation qualities relevant to UHDR research applications: \SI{1}{\mega\electronvolt} electrons, \SI{100}{\mega\electronvolt} protons, \SI{145}{\mega\electronvolt/u} helium and \SI{240}{\mega\electronvolt/u} carbon ions. The LET, obtained from single-track simulations, covers \SIrange{0.2}{14}{\kilo\electronvolt/\micro\metre}. Energy loss is scored in a water cylinder with depths of $10$, $7$, $5$ and \SI{2}{\micro\metre}, respectively, to ensure that the primary-particle LET remains constant along the depth (track-segment conditions). The cylinder radius is set to \SI{10}{\micro\metre} to capture even very distant secondary electrons produced by the primary radiation, and additional water volumes are placed upstream and downstream of the main target (depth \SI{0.2}{\micro\metre}) to account for forward and backward scattering, thereby ensuring secondary particle equilibrium.
The number of independent histories, from primary particles, is chosen in each case so that at least \SI{4}{\mega\electronvolt} is deposited in the volume. 
We investigate the subsequent evolution of chemical species in a cell-like medium at neutral pH and ambient temperature. Defining this environment is not straightforward, as the literature does not provide a consistent representation of such typical biological conditions, owing to the lack of an established chemical reaction network including species concentrations and well-characterized molecular rate constants~\cite{wardman_approaches_2022, dkondo_effect_2025, camazzola_including_2025}. Following the methodology of Refs.~\cite{michaels_model_1978, camazzola_including_2025}, we assume spatially homogeneous, time-varying concentrations of a generic biomolecule RH and an antioxidant XSH, set to $43$~mM and $4$~mM, respectively. Here, RH denotes the combined pool of proteins, amino acids, and nucleotides, with reaction rates taken as weighted values across the different molecular species. XSH denotes the intracellular concentrations of glutathione and ascorbate, applying the same weighting assumptions to their reaction rates. In the same way, diffusion coefficients are specified for the main reactants, RH and XSH, as well as for all corresponding products, using weighted sums over the various molecules and products. In addition to RH and XSH, we assume a fully oxygenated environment with pO$_2 = 21\%$~O$_2$ ($[\ch{O_2}] = \SI{0.27}{\milli M}$), which corresponds to conditions typically used to model cells in {\it in vitro} experiments, when specific hypoxic devices are used.

Every run returns the chemical yields in terms of G-values, defined as the total number of molecules present at time $t$ per $\SI{100}{\eV}$ of total deposited energy $E(t)$ in the main volume, together with the radial distribution of each species in time. 

From \SI{1}{\pico\second} until \SI{10}{\micro\second}, we model the system as a discrete reaction--diffusion process with fixed parameters, capturing intratrack chemistry and scavenging by background solute molecules. Beyond \SI{10}{\micro\second}, we treat composition and geometry with separate tools: the kinetics are propagated by converting the stochastic discrete system into a less expensive set of deterministic local ordinary differential equations (ODE), and subsequently into a global one over the track domain, implemented in TRAX-CHEMxt~\cite{camazzola_including_2025}, following the reduced impact of heterogeneity.
Within this framework, we connected the \SI{10}{\micro\second} output of TRAX-CHEM to TRAX-CHEMxt as an input; the code evolves both distribution shape and chemical composition, but at different times it evaluates the possibility of changing the chemical distribution from local to homogeneous (in order to speed up the computation), hence, we gradually lose spatial information.
We recover the geometry analytically: assuming that on timescales greater than \SI{10}{\micro\second} (1) consumption is effectively first order, with a loss rate $k(t)=-\dot M/M$ ($M$ the number of molecules), independent of position; (2) there is no production, or production only from a parent sharing the same diffusion coefficient $d$; and (3) the medium is unbounded and invariant along the track axis. 

Under assumptions (1)--(3), the reaction--diffusion equation for the concentration of a given molecule, $\partial_t C=d\nabla^{2}C-k(t)C$, is separable. Setting $C=M f$ with $\int\!f\,\mathrm{d}^2x=1$ and $\dot M=-k(t)M$, the decay term cancels exactly, leaving $\partial_t f \;=\; d\,\nabla^{2} f\,$. A quantile is given by an integral of the shape function $f$, and therefore depends only on $f$. Since $f$ follows pure diffusion, its temporal evolution is obtained by convolving with an isotropic Gaussian of variance $s^{2}=2d(t-t_0)$; each molecule performs an independent Gaussian displacement with per-axis width $s$. Consequently, we can propagate the positions of the molecules produced by the MC simulation and derive a closed-form expression for the quantiles $R_p(t)$, i.e., the radius containing a fraction $p$ of the species present at time $t$. The derivation and validation of the underlying assumptions are provided in Appendix~\ref{app:trackdim}.
%
%
%
%%----------------------------------
\section{Results and Discussions}
%-----------------------------------
In the following, we apply the developed theoretical framework to specific physico-chemical processes and real irradiation setups to evaluate the effects of inter-track probability in realistic cases. We study the dependence of track proximity on the irradiation and process parameters.
%-------------------------------
\subsection{Dependence of proximity probability on radiation and space/time parameters}
\label{sec:irrscales}
%-------------------------------------
Using the threshold kernel, the average number of neighbours factorises as
%-------------------------------------------
\begin{equation}
\label{eq:mu_fluence}
\langle\mu\rangle \;=\; \pi\Delta_R^{2}\,\Phi_\Delta(\Delta_T)
\qquad
\Phi_\Delta(\Delta_T) \;=\; \frac{\varrho\,D_\Delta(\Delta_T)}{\mathrm{LET}} 
\end{equation}
%--------------------------------------------
where $ \Phi_\Delta$ is the average primary particle fluence, $D_\Delta(\Delta_T)$ is the dose deposited within the proximity temporal window of width $2\Delta_T$, which can be evaluated at given
$\langle\dot{D}\rangle$ by averaging over the appropriate time delivery sequences according to Eqs.~\ref{eq:lambda-dose-rate}, while $R$ cancels, as expected, since $\langle\mu\rangle$ is a local observable, insensitive to the extent of the irradiated field up to the boundary correction negligible for $\Delta_R\ll R$. 

\begin{figure}
    \centering
    \begin{tikzpicture}
        % image scaled to the text width; (0,0)-(1,1) span the whole image
        \node[anchor=south west, inner sep=0] (image) at (0,0) {\includegraphics[width=\textwidth]{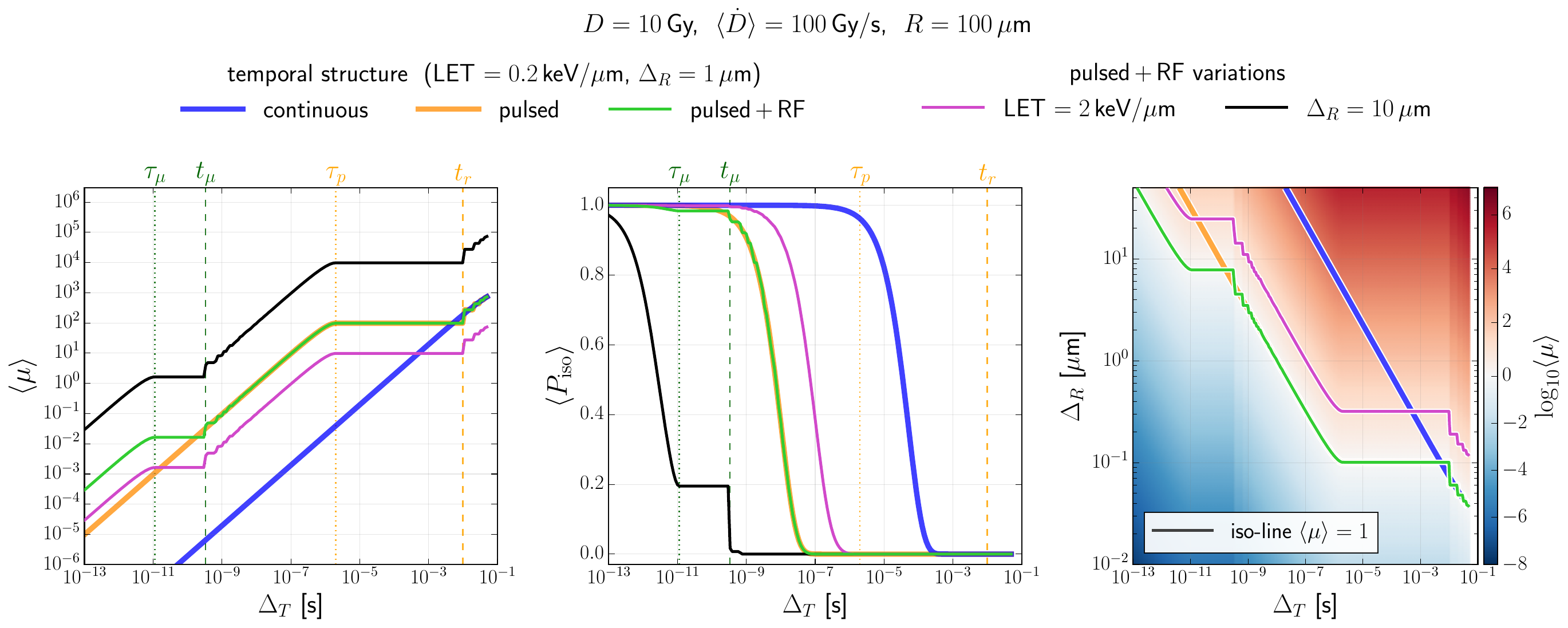}};
        \begin{scope}[x={(image.south east)}, y={(image.north west)}]
            % panel labels, just above the top-left corner of each panel
            \node[anchor=north west, font=\bfseries] at (0.02, 0.785) {(a)};
            \node[anchor=north west, font=\bfseries] at (0.355, 0.785) {(b)};
            \node[anchor=north west, font=\bfseries] at (0.69, 0.785) {(c)};
        \end{scope}
    \end{tikzpicture}
\caption{Track proximity across temporal beam structures and irradiation parameters in UHDR delivery.
All curves share the irradiation parameters: $D=\qty{10}{\gray}$ delivered at $\langle\dot D\rangle=\qty{100}{\gray\per\second}$ over a field of radius $R=\qty{100}{\micro\metre}$. Three temporal structures presented at $\mathrm{LET}=\qty{0.2}{\kilo\electronvolt\per\micro\metre}$ and $\Delta_R=\qty{1}{\micro\metre}$: continuous (blue); pulsed (orange), with $n_p=10$ pulses of duration $\tau_p=\qty{2}{\micro\second}$ every $t_r=\qty{10}{\milli\second}$ ($DPP=\qty{1}{\gray}$, $\dot D_p=\qty{5e5}{\gray\per\second}$); and pulsed+RF (green), in which each pulse is further bunched at $f_{\rm RF}=\qty{3}{\giga\hertz}$ into micro-pulses of duration $\tau_\mu\simeq\qty{11}{\pico\second}$ every $t_\mu=\qty{334}{\pico\second}$ ($\dot D_\mu=\qty{1.5e7}{\gray\per\second}$). The pulsed+RF delivery is then varied by raising either the LET to \qty{2}{\kilo\electronvolt\per\micro\metre}—a value achievable within the same radiation quality—(magenta) or $\Delta_R$ to \qty{10}{\micro\metre} (black). {\bf (a)} Mean number of neighbors $\langle\mu\rangle$ and {\bf (b)} mean isolation probability $\langle P_{\rm iso}\rangle$ versus $\Delta_T$; vertical lines mark $\tau_\mu$, $t_\mu$ (dark green) and $\tau_p$, $t_r$ (orange). {\bf (c)} $\log_{10}\langle\mu\rangle$ over the  $(\Delta_T,\Delta_R)$ plane for pulsed+RF at $\mathrm{LET}=\qty{0.2}{\kilo\electronvolt\per\micro\metre}$, with the $\langle\mu\rangle=1$ iso-lines of the three temporal structures and of the $\mathrm{LET}=\qty{2}{\kilo\electronvolt\per\micro\metre}$ variation (colours as in (a)); the green and black curves of (a) are horizontal cuts of this map at $\Delta_R=1$ and \qty{10}{\micro\metre}.}
    \label{fig:paramass}
\end{figure}

Fig.~\ref{fig:paramass}(a) reports calculated values of $\langle\mu\rangle$ as a function of $\Delta_T$, with $\Delta_R$ fixed at a typical value of $1\mu$m (approximately corresponding to the track radius, determined by the physics stage, see section~\ref{sec:trackstruct}) and in different delivery conditions for fixed dose, ADR, and $R$.
As expected, $\langle \mu \rangle$ monotonically increases with $\Delta_T$, and in particular it does so linearly in continuous delivery (blue line). As the pulsed time delivery is used (orange line), two time parameters are included, the pulse repetition time $t_r$ ad width $\tau_p$, which sets the boundaries where the curve changes the shape: while
for $\Delta_T \gg t_r$ the pulsed structure is averaged out and the effect depends only on the ADR, thus coinciding with continuous delivery curve,  when $\Delta_T<t_r$ intra-pulse dose rate becomes relevant and $\langle \mu \rangle$ is proportional to the dose cumulated in a single pulse $DPP$ (therefore constant), until it  decreases down to  $\tau_p$ or less, where linearity with $\Delta_T$ is recovered, but with proportionality to  to $\dot D_p$ instead than to ADR. Adding the RF introduces the micro-pulsation time parameters $\tau_\mu$ and $t_\mu$, which act qualitatively as  $\tau_p$ and $t_r$ on different scales. In general, the effects of pulsed irradiation become visible when the characteristic time scales of the problem (represented by $\Delta_T$) are comparable to the characteristic times of irradiation. 
%
%--------------------------------------------------
%
%----------------------

The parameters $\langle\dot{D}\rangle$, $\mathrm{LET}$ and $\varrho$ determine the areal track density per unit dose delivered and scale $\langle \mu \rangle$ multiplicatively. As follows from Eqs.~\ref{eq:mu_fluence}, this shifts the log–log curve vertically without changing its shape, as illustrated by the magenta line for a higher LET. %producing a 10fold smaller fluence. 
Changing the space window parameter similarly acts multiplicatively and rigidly shifts the curves, although proportionally to $\Delta_R^2$, producing a two-order-of-magnitude shift for $\Delta_R = \SI{10}{\micro\metre}$ (order of cell radius).
The total dose $D$, instead, does not appear in Eq.~\ref{eq:mu_fluence}: $\langle\mu\rangle$ depends on the dose $D_\Delta$ delivered within the coincidence window, while, at fixed temporal structure, $D$ only sets the total delivery time $T_I$ ($\simeq\qty{0.1}{\second}$ in Fig.~\ref{fig:paramass}). Therefore $\langle\mu\rangle$ is independent of $D$ as long as the window is shorter than the delivery, and becomes proportional to it only when the window spans the whole delivery, $2\Delta_T\gtrsim T_I$, where all temporal structures reach the same ceiling $\langle\mu\rangle=\pi\Delta_R^{2}\varrho D/\mathrm{LET}$. In the pulsed regime $\tau_p\lesssim\Delta_T\lesssim t_r$ the relevant dose is thus $DPP$, not $D$, and a change of $D$ affects $\langle\mu\rangle$ only if it also changes $DPP$ or the dose rate. 

Panel (b) of Fig.\ \ref{fig:paramass} recasts the same information in terms of the void probability $\langle P_{\rm iso}\rangle$, i.e.\ the fraction of tracks that cross the target with no neighbours inside the coincidence spatio-temporal volume.
$\langle P_{\rm iso}\rangle$ depends exponentially on $\mu$, which implies its saturation to 0 and 1, giving it a sigmoidal shape with the dynamical range confined in correspondence with the range of $\langle\mu\rangle\sim0.1$--$10$.
The pulsed irradiation modality appears to reduce $\langle P_{\text{iso}}\rangle$ by shifting the curves to the left with respect to continuous irradiation, as an effect of increasing $\langle \mu \rangle$ in the relevant range. Increasing $\Delta_R$ has a similar effect, which, for the chosen value of $10$~$\mu$m, makes the crossover of $t_\mu$ (black line) less visible for $\Delta_R=1\mu$m due to saturation. Conversely, direct reduction of fluence shifts the curve to the right. 
The two functions bring useful complementary information: we use $\langle\mu\rangle$ where the magnitude of the local track population matters, and $\langle P_{\rm iso}\rangle$ where the question is the binary one of whether a reference track evolves alone. 

Panel (c) shows a $\log_{10}\langle\mu\rangle$ heatmap of the micropulsed structure in the $(\Delta_R,\Delta_T)$ plane. Panel (a) corresponds to horizontal slices of this map at $\Delta_R=\qty{1}{\micro\metre}$ (green) and $\Delta_R=\qty{10}{\micro\metre}$ (black). A few iso-$\langle\mu\rangle$ lines corresponding to the various time structures illustrated in panel (a) (green, orange, and blue curves), together with LET (purple). Since Eq.~\ref{eq:mu_fluence} factorises, the set of points satisfying $\langle\mu\rangle=c$ is
\begin{equation}
\label{eq:isoline}
\Delta_R^{(c)}(\Delta_T)\;=\;\left[\frac{c}{\pi\,\Phi_\Delta(\Delta_T)}\right]^{1/2},
\end{equation}
which implies $\Delta_R\propto\Delta_T^{-1/2}$ with coefficient that varies as previously at the cross-over of $\Delta_T$ with the irradiation time parameters. As a consequence, the iso-$\mu$ lines are piecewise linear functions with slope $-1/2$ shifted and connected in the crossover regions, except for continuous delivery, which is a single line with the same slope.
Here too, varying $\Delta_R$, $\langle\dot D\rangle$, or LET moves the curves vertically, which is equivalent to adjusting the iso-value c. This changes the value of $\Delta_R$ at which a specified level of track proximity is reached. In the lower-left (blue) regions of the plane, the tracks remain separate at the corresponding space–time scales, whereas in the upper-right (red) region, they overlap.

While so far we have regarded $\Delta_R$ and $\Delta_T$ as variables, they are rather characteristic space/time scales fixed by the considered process and evaluated for the chemical stages of the radiobiological cascade in the next section. 
We make here some preliminary quantitative considerations.
%
%----------------------
\subsection{Spatio-temporal evolution of the chemical track}
\label{sec:trackstruct}
%----------------------------------------------------
We have derived an explicit expression for track cumulation $\langle \mu \rangle$ in terms of $(\Delta_R,\Delta_T)$. In practice, however, these two quantities are not independent inputs: they are fixed by the process of interest, whereas the irradiation conditions determine the remaining parameters. We can therefore assess whether track cumulation is quantitatively significant for a given process under different irradiation regimes and, in turn, test the proposed hypothesis that it may contribute to specific UHDR response effects.

\begin{figure}[t]
    \centering
    \includegraphics[width=0.98\linewidth]{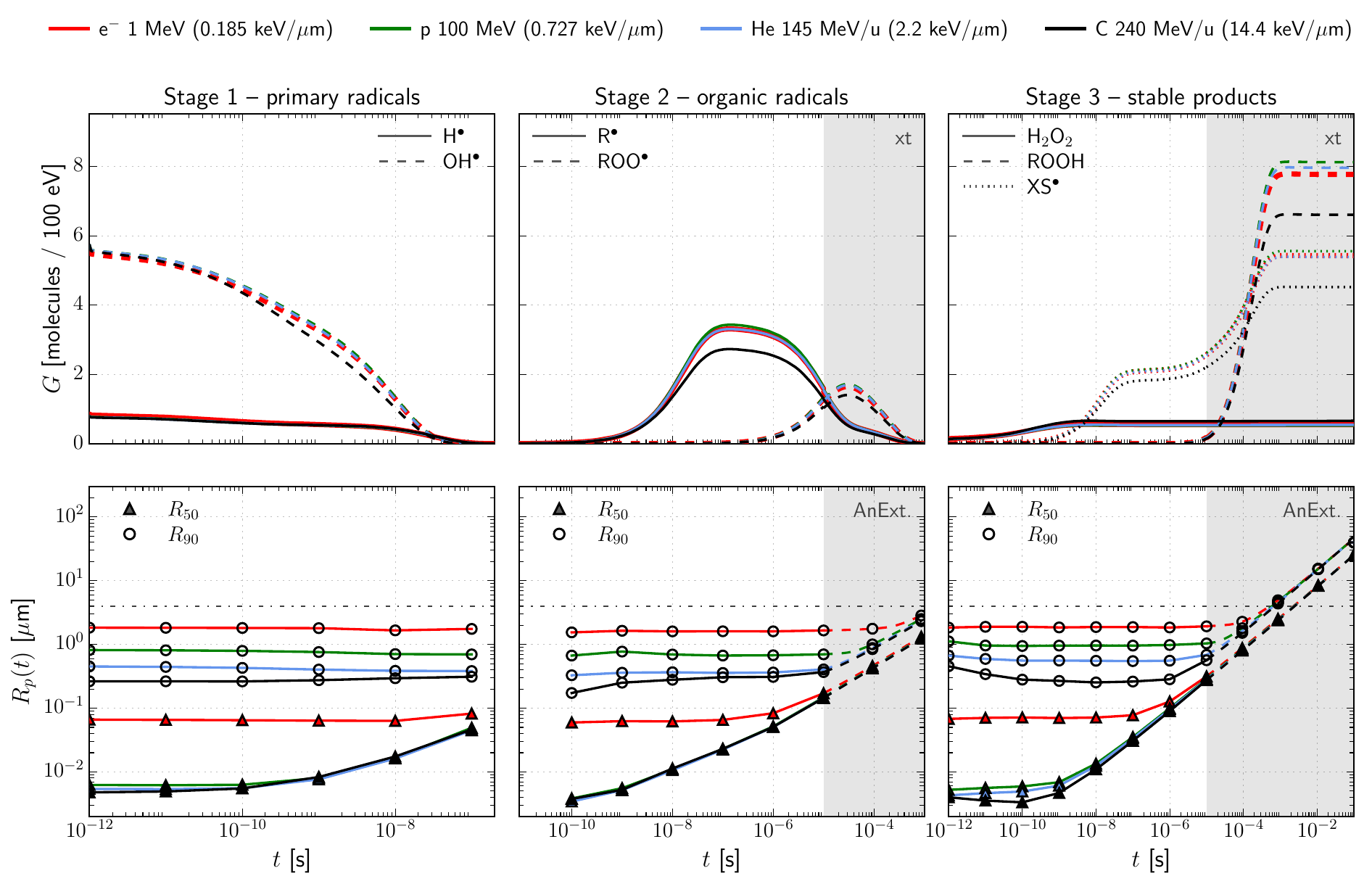}
    \caption {Time evolution of radical yields and spatial quantiles across chemical stages and radiation qualities. The upper row shows three subplots corresponding to the three chemical stages. Different line styles and colors represent the chemical species' $G$-values across the four radiation qualities. Chemical yields up to \SI{10}{\micro\second} are derived from TRAX-CHEM simulations, whereas yield data beyond this point (indicated by the shaded gray region "xt") are produced using TRAX-CHEMxt. The lower row displays the time evolution of two quantiles ($50\%$, represented by triangles; $90\%$, represented by circles) across the three stages, using the same radiation quality color coding as the upper row. Similarly, quantiles up to \SI{10}{\micro\second} are calculated directly from TRAX-CHEM simulation outputs, whereas those in the gray region are determined using the analytical extension (AnExt).}
    \label{fig:trackstruct}
\end{figure}

Figure~\ref{fig:trackstruct} presents the ensemble-averaged results of the calculation described in Sec.~\ref{sec:Mtrackstruct}. Following the classification in Ref.~\cite{camazzola_including_2025}, we group the species into three partially overlapping time domains, each represented in Fig.~\ref{fig:trackstruct} by its dominant species: the primary water radicals \ch{OH^.}, \ch{e^-_{aq}} and \ch{H^.} (stage~1); the biomolecular radicals \ch{R^.} and \ch{ROO^.} (stage~2); and the long-lived products \ch{H2O2}, \ch{ROOH} and \ch{XS^.} (stage~3). These species form the basis of the biochemical reaction networks used in ODE models of radical--radical recombination under UHDR conditions~\cite{battestini_multiscale_2025, labarbe_physicochemical_2020, wardman_approaches_2022}.

The top row of Fig.~\ref{fig:trackstruct} presents the G-values for all four radiation qualities, with a separate panel for each stage. During stage~1, primary species are depleted through intratrack reactions and biological scavenging. The balance between these processes depends on radiation quality: increasing LET raises the density of primary species within the track, accelerating reactions among them. Intratrack reactions therefore account for more primary loss at high LET. At low LET, where primary concentrations are much lower, fewer primaries react within the track, and the G-values show that scavengers consume a larger fraction. Regardless of radiation quality, scavenging leads to complete depletion of the primary species within about \SI{100}{\nano\second}.

In stage~2, \ch{R^.} and \ch{ROO^.} are formed by primaries and then consumed by oxygen and antioxidants, respectively; the former disappears within \SI{100}{\micro\second}, whereas the latter persists up to \SI{1}{\milli\second}. Here too, the differences can be attributed to the larger number of primaries undergoing intratrack interactions at higher LET because of their higher local concentration, while at low LET the primaries are more separated and therefore react predominantly with scavengers. Consequently, \ch{R^.} reaches its largest peak for electrons, and the smallest for carbons, and the same trend is observed for \ch{ROO^.}. Stage~3 tracks the long-lived products: hydrogen peroxide remains the most stable after its early formation, whereas \ch{ROOH} and \ch{XS^.} continue to be produced up to the ms timescale due to the chain reaction \ref{eq:R-ROOchain}. 

The bottom row uses the radial quantiles $R_p$ at $p=0.5$ and $0.9$ to show how the spatial distribution of species changes over time\footnote{For $p > 0.9$, just a few high-energy $\delta$-rays determine the quantiles for the entire data set.}. At early times, electrons differ from other radiation types: their low LET and strong Coulomb scattering produce a more diffuse track and thus a relatively large $R_{50}$. By roughly 10 microseconds (stage~2 panel), however, the quantiles for different radiation types begin to converge as diffusion blurs the spatial differences they capture. At that point, the diffusion length is on the order of $\SI{100}{\nano\metre}$, comparable to or greater than the earlier $R_{50}$.

The stage~3 panel traces the full evolution of hydrogen peroxide, the fastest-diffusing species during this stage. After \SI{0.1}{\milli\second}, its quantiles are nearly the same across LET values because diffusion dominates over the initial track geometry. For every LET value considered, the track grows to approximately the radius of a cell nucleus by about \SI{10}{\milli\second}. Because we set $R = \text{cell radius}$, we model these species after that time as a background within the target rather than as part of an individual track.

For any given chemical species, this analysis returns the space/time scales over which it is present, associating $R_p$ with $\Delta_R$ and the lifetime of the species with $\Delta_T$.
%
%--------------------------
%---------------------------------------------
\subsection{Stage-resolved track proximity in UHDR deliveries}
\label{sec:stageprox}
\begin{figure}
    \centering
    \begin{tikzpicture}
        \node[anchor=south west, inner sep=0] (image) at (0,0) {\includegraphics[width=\textwidth]{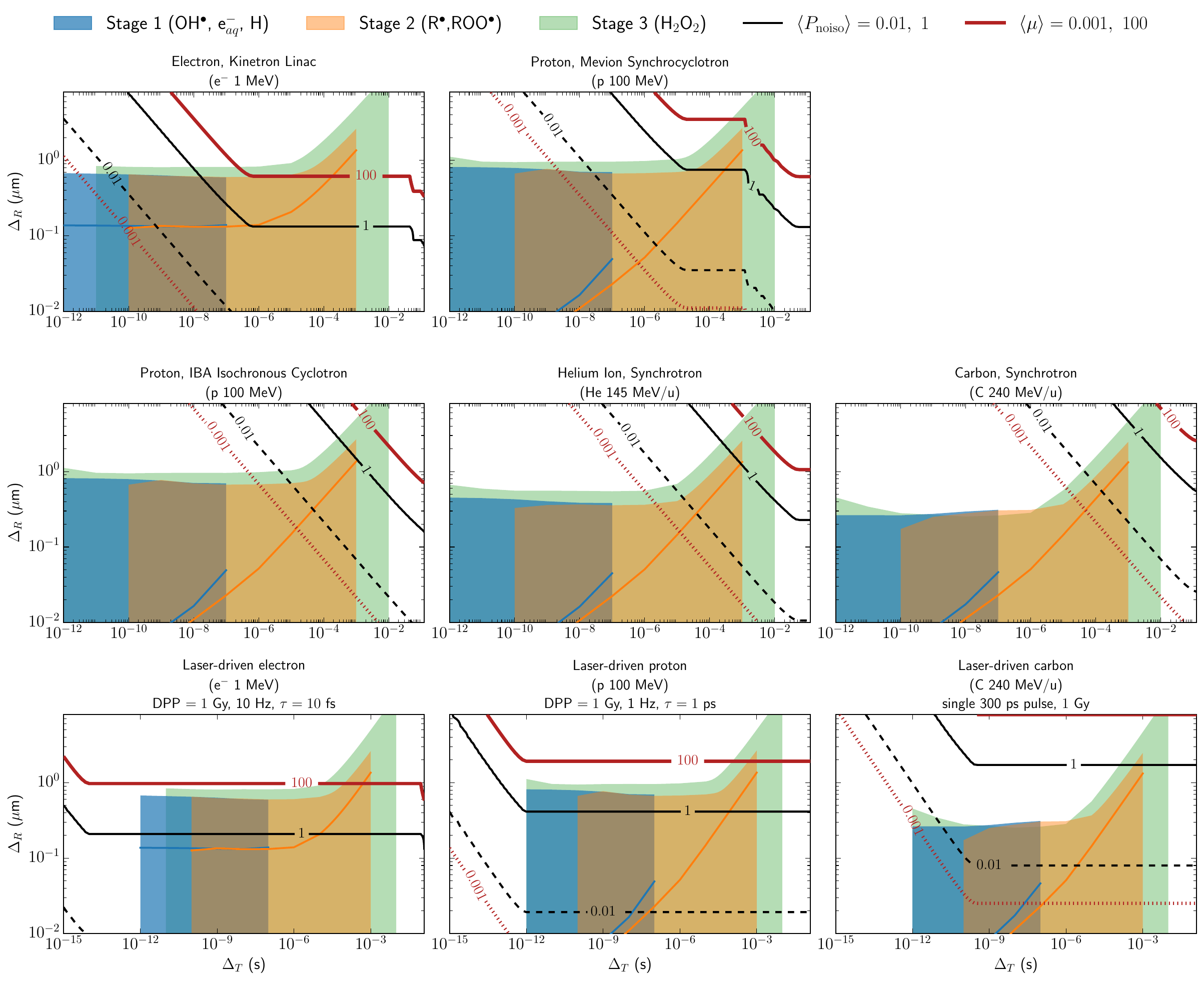}};
        \begin{scope}[x={(image.south east)}, y={(image.north west)}]
            \node[anchor=north west, font=\bfseries] at (0.02, 0.95) {(a)};
            \node[anchor=north west, font=\bfseries] at (0.355, 0.95) {(b)};
            \node[anchor=north west, font=\bfseries] at (0.02, 0.635) {(c)};
            \node[anchor=north west, font=\bfseries] at (0.355, 0.635) {(d)};
            \node[anchor=north west, font=\bfseries] at (0.69, 0.635) {(e)};
            \node[anchor=north west, font=\bfseries] at (0.02, 0.315) {(f)};
            \node[anchor=north west, font=\bfseries] at (0.355, 0.315) {(g)};
            \node[anchor=north west, font=\bfseries] at (0.69, 0.315) {(h)};
        \end{scope}
    \end{tikzpicture}
    \caption{Stage-resolved proximity landscapes of eight UHDR delivery conditions (parameters in Table~\ref{tab:irrconditions}). Each panel reproduces the $(\Delta_T,\Delta_R)$ plane of Fig.~\ref{fig:paramass}(c) for one delivery and overlays the spatio-temporal extent of the corresponding chemical track (Fig.~\ref{fig:trackstruct}), reading $\Delta_T$ as the track age $t$ and $\Delta_R$ as the radial quantile $R_p(t)$. Shaded regions span $0\le\Delta_R\le R_{90}(t)$ for stage~1 (blue; \ch{OH^.}, \ch{e^-_{aq}}, \ch{H^.}; \qty{1}{\pico\second}--\qty{100}{\nano\second}), stage~2 (orange; \ch{R^.}, \ch{ROO^.}; \qty{100}{\pico\second}--\qty{1}{\milli\second}) and stage~3 (green; \ch{H2O2}, the most mobile long-lived product, from its formation to \qty{10}{\milli\second}). Solid lines of the same colour give $R_{50}(t)$ for stages~1 and~2. $R_{50}$ is not drawn for stage~3, which is relevant only at late times, when \ch{H2O2} has spread far beyond its initial core. Radii beyond \qty{10}{\micro\second} are obtained with the analytical propagation of Appendix~\ref{app:trackdim}. Isolines: $\langle\mu\rangle=10^{-3}$ (red dotted) and $100$ (red solid); $\langle P_{\rm niso}\rangle=0.01$ (black dashed) and $1$ (black solid, drawn at $0.99$, i.e.\ within $1\%$ of unity). Track structure and LET are those of the MC qualities: \qty{1}{\mega\electronvolt} electrons (a,f), \qty{100}{\mega\electronvolt} protons (b,c,g), \qty{145}{\mega\electronvolt/u} helium (d) and \qty{240}{\mega\electronvolt/u} carbon ions (e,h). Macro-pulsed beams: (a) electron linac and (b) proton synchrocyclotron. QC beams: (c) proton isochronous cyclotron, (d) helium and (e) carbon-ion synchrotron. Idealised laser-driven sources: (f) electrons ($DPP=\qty{1}{\gray}$, $\tau_p=\qty{10}{\femto\second}$, \qty{10}{\hertz}), (g) protons ($DPP=\qty{1}{\gray}$, $\tau_p=\qty{1}{\pico\second}$, \qty{1}{\hertz}) and (h) carbon ions (single \qty{300}{\pico\second} pulse of \qty{1}{\gray}). Panels (a)--(g) deliver $D=\qty{10}{\gray}$. The RF microstructure listed in Table~\ref{tab:irrconditions} is not included; it would raise $\langle\mu\rangle$ only for $\Delta_T\lesssim t_\mu$.}
    \label{fig:stageschem}
\end{figure}

%-----------------------------------------------
We now combine the statistics of Sec.~\ref{sec:irrscales} with the chemical track of Sec.~\ref{sec:trackstruct} to quantify proximity at each stage.
Figure~\ref{fig:stageschem} reports results for different delivery conditions grouped into macro-pulsed (a,b), QC (c--e) and idealised laser-driven (f--h) beams (Table~\ref{tab:irrconditions}, Appendix~\ref{app:uhdrIC} and detailed delivery conditions reported in the Figure caption).  
As shown in Sec.~\ref{sec:irrscales}, neither $D$ nor the field radius $R$ enters $\langle\mu\rangle$ directly: $R$ cancels for $\Delta_R\ll R$, and $D$ only fixes the delivery time $T_I$, beyond which ($2\Delta_T\gtrsim T_I$) $\langle\mu\rangle$ saturates. For (a)--(g), $T_I\geq\qty{50}{\milli\second}$, so the landscapes are independent of $D$ over the chemical time scales shown. For (h), $D$ coincides with the DPP, and since the repetition period of such sources, $\gtrsim\qty{0.1}{\second}$ as for (f) and (g), far exceeds these time scales, repeating its pulse up to \qty{10}{\gray} would leave the landscape unchanged: as for (f) and (g), it is set by the DPP.

The shaded bands in Fig.~\ref{fig:paramass}(c) belong to a single track: with $\Delta_T$ read as the track age $t$ and $\Delta_R$ as a radial quantile $R_p(t)$ (Fig.~\ref{fig:trackstruct}), each band covers the region occupied by the species during its lifetime, up to the envelope radius $R_{90}$, with the core radius $R_{50}$ containing half of the species. The bands depend on the radiation quality and the medium. The isolines, levels of $\langle\mu\rangle$ (Eq.~\ref{eq:isoline}) and of $\langle P_{\rm niso}\rangle\equiv1-\langle P_{\rm iso}\rangle$, depend instead on the delivery and the LET.

At a point $(t,R_p(t))$ on a band, a neighbour is counted if it arrives within $\pm t$ of the reference, lies no more than $R_p(t)$ from the reference axis, and deposits its energy in the region occupied by the reference's species.\footnote{At negative lag, the neighbour's chemistry is already evolving where the reference deposits energy; at positive lag, the neighbour deposits energy within the reference's still-populated envelope.}.
When a band edge lies above an isoline, the stage meets or exceeds the proximity threshold indicated by that isoline. The crossing age marks when that threshold is reached. This geometric co-location is necessary but not sufficient for reaction occurrence.

Three of the isolines separate four levels of proximity: below $\langle P_{\rm niso}\rangle=0.01$, fewer than one track in a hundred has a neighbour, so the tracks can be considered  isolated, and the isoline $\langle\mu\rangle=10^{-3}$ shows how deep the isolation is; between $0.01$ and $0.99$, isolated and accompanied tracks coexist, in variable proportions; above $\langle P_{\rm niso}\rangle=0.99$, almost every track has a neighbour; above $\langle\mu\rangle=100$, they are crowded, each has on average more than a hundred neighbours, a number whose Poisson fluctuation, $1/\sqrt{\langle\mu\rangle}$, is below $10\%$. Unless stated otherwise, levels and times below refer to the envelope. Table~\ref{tab:stagemu} gives $\langle\mu\rangle$ at both radii at the end of stages~1 and~2.

%
%--------------------------
%--------------------------
\subsubsection*{Stage~1: primary radicals} 
%---------------------------
%
As established previously in Fig.~\ref{fig:trackstruct}, primary radicals are scavenged within approximately $\approx\qty{100}{\nano\second}$, so proximity during stage 1 is governed by the dose $D_\Delta$ deposited within $\pm\qty{100}{\nano\second}$ of a track. The threshold dose $D^*_\Delta$ for the stage to be accompanied ($\langle P_{\text{niso}}\rangle \sim 1$) depend only on LET and radius of the stage is a property of the radiation quality, the same for every delivery of that quality: at the envelope, $\approx\qty{0.13}{\gray}$ for electrons (a, f), \qty{0.35}{\gray} for protons (b, c, g), \qty{3.5}{\gray} for helium (d) and \qty{30}{\gray} for carbon ions (e, h). At these doses the electron and proton thresholds require intra-pulse dose rates of $\approx6\times10^{5}$ and $\approx2\times10^{6}$~Gy/s, which, among the accelerators of Table~\ref{tab:table_param}, only electron linacs in the upper part of their range reach.

Comparing $D_\Delta$ (Table~\ref{tab:stagemu}) with $D^*_\Delta$ sorts the deliveries into three groups. The QC beams (c--e) fall short by more than four orders of magnitude and are isolated ($\langle\mu\rangle<10^{-3}$). The synchrocyclotron (b) and laser-driven carbon ions (h) fall short by factors of $\approx100$ and $\approx30$, (b) because of its intra-pulse dose rate of $\sim10^{4}$~Gy/s, (h) because of their high LET, although their whole pulse falls within the window; both are partially accompanied only towards the end of the stage. The pulsed low-LET deliveries that deposit about one gray within the stage, (a), (f) and (g), are accompanied. Only for electrons is the core within reach as well, since the deposited dose is comparable with its threshold $\approx\qty{2}{\gray}$. Most of their tracks have neighbours even within $R_{50}$, whereas only $\approx6\%$ of the proton tracks of (g) do.

Considering either the core or the envelope is significant in terms of possible chemical interactions, as the core at this stage has a concentration order of magnitude higher than the rest of the track (as shown by the difference between quantiles $50$ and $90$). Because intertrack reactions among primary radicals are second order in concentration, envelope proximity alone (b, g, h) is a much weaker indication of intertrack chemistry than the core proximity approached by electrons (a, f).

The LET enters $D^*_\Delta$ twice, through the number of tracks per unit dose, $\varrho/\mathrm{LET}$, and through the smaller radii of ion tracks. As a result, a carbon-ion track requires $\approx230$ times the dose of an electron track to have a neighboring track, supporting the fluence-based conclusion of Ramos-M\'endez et al.~\cite{ramosmendez_let_dependent_2020} that stage-1 proximity is a low-LET phenomenon. In the instantaneous-delivery limit ($T_I\le\Delta_T$, so that $D_\Delta=D$), the same relation reduces to the overlap model of Thompson et al.~\cite{thompson_investigating_2023}. Their mean track count within a track area, $N\pi r^2/A_T$, corresponds to $\langle\mu\rangle$; their overlap probability, $1-(1-\pi r^2/A_T)^N$, matches $\langle P_{\rm niso}\rangle$ up to terms of order $1/N$, and their expected overlap count per track is $\langle\mu\rangle/2$ because each pair is counted only once. Using their inputs for \qty{100}{\mega\electronvolt} protons (LET and $R_{80}$ at \qty{100}{\nano\second}), the models agree within $0.2\%$: \num{7.59} versus \qty{7.60}{\gray} for one overlap per track and \num{17.47} versus \qty{17.49}{\gray} for an overlap probability of $0.99$.%

%--------------------------
\begin{table}[t]
\centering
\caption{Stage-resolved coincidence statistics for the conditions of Fig.~\ref{fig:stageschem}. $D_\Delta$ is the track-averaged dose delivered within $\pm t$ of the reference arrival; $\langle\mu\rangle_{R_{50}}$ and $\langle\mu\rangle_{R_{90}}$ are the mean numbers of neighbouring tracks whose axes fall within the core and envelope radii of the stage at age $t$ (Fig.~\ref{fig:trackstruct}), evaluated at the end of stage~1 ($t=\qty{0.1}{\micro\second}$) and of stage~2 ($t=\qty{1}{\milli\second}$). Values are rounded to two significant figures.}
\label{tab:stagemu}
\small
\begin{adjustbox}{max width=\textwidth}
\begin{tabular}{l ccc ccc }
\toprule
 & \multicolumn{3}{c}{Stage 1, $t=\qty{0.1}{\micro\second}$} & \multicolumn{3}{c}{Stage 2, $t=\qty{1}{\milli\second}$} \\
\cmidrule(lr){2-4}\cmidrule(lr){5-7}
Condition & $D_\Delta$ [Gy] & $\langle\mu\rangle_{R_{50}}$ & $\langle\mu\rangle_{R_{90}}$ & $D_\Delta$ [Gy] & $\langle\mu\rangle_{R_{50}}$ & $\langle\mu\rangle_{R_{90}}$ \\
\midrule
(a) e$^-$, linac & $0.65$              & $1.3$               & $24$                & $2.5$   & $4.3\times10^{2}$ & $1.5\times10^{3}$  \\
(b) p, synchrocyclotron      & $3.1\times10^{-3}$  & $2.0\times10^{-4}$  & $3.9\times10^{-2}$  & $0.31$  & $14$              & $48$             \\
(c) p, isochronous cyclotron & $7.8\times10^{-6}$  & $4.9\times10^{-7}$  & $9.7\times10^{-5}$  & $0.078$ & $3.4$             & $12$             \\
(d) He, synchrotron          & $3.7\times10^{-5}$  & $6.6\times10^{-7}$  & $4.7\times10^{-5}$  & $0.37$  & $5.4$             & $19$       \\
(e) C, synchrotron           & $1.5\times10^{-5}$  & $4.8\times10^{-8}$  & $2.0\times10^{-6}$  & $0.14$  & $0.38$            & $1.3$      \\
(f) e$^-$, laser-driven     & $1.0$               & $2.0$               & $36$                & $1.0$   & $1.8\times10^{2}$ & $6.1\times10^{2}$ \\
(g) p, laser-driven         & $1.0$               & $6.3\times10^{-2}$  & $12$                & $1.0$   & $44$              & $1.5\times10^{2}$  \\
(h) C, laser-driven         & $1.0$               & $3.3\times10^{-3}$  & $0.14$              & $1.0$   & $2.6$             & $9.2$    \\
\bottomrule
\end{tabular}
\end{adjustbox}
\end{table}
%--------------------------
\subsubsection*{Stage~2: organic radicals}
%---------------------------
Stage~2 is the first stage in which no UHDR delivery leaves its tracks isolated. Here, $\langle\mu\rangle=\pi R_p^2(t)\,\Phi_\Delta(t)$ (Eq.~\ref{eq:mu_fluence}) still depends on the radiation quality through the radii, whose quantiles begin to converge only after $\approx\qty{10}{\micro\second}$. This dependence is nonetheless secondary to that on the fluence $\Phi_\Delta(t)$, which varies by orders of magnitude between deliveries and alone distinguishes those of the same quality. It behaves differently in the two delivery modes:
%---------------
\begin{equation}
\label{eq:mu_stage2}
\Phi_\Delta(t)=\frac{\varrho}{\mathrm{LET}}
\begin{cases}
DPP & \text{(pulsed, }\tau_p\ll t<t_r),\\[0.5ex]
2\langle\dot D\rangle\,t & \text{(quasi-continuous)}.
\end{cases}
\end{equation}
%---------------
In pulsed beams, the whole pulse falls within the window once $t\gtrsim\tau_p$: the DPP alone sets the number of neighbours, whatever the ADR, and the instantaneous dose rate only sets how early it is reached, through $\tau_p=DPP/\dot D_p$. After that time, the counts grow only with the radius, by one to two orders of magnitude over the stage for the pulsed sources (Table~\ref{tab:stagemu}). The low-LET pulses of (a), (f) and (g) thus make their tracks crowded within the stage; the synchrocyclotron (b) is accompanied once its \qty{20}{\micro\second} pulse is complete, and laser-driven carbon ions (h), whose \qty{1}{\gray} pulse contains few tracks, only in the last few hundred microseconds. In QC beams, instead, the dose within the window keeps growing at a rate set by the ADR, from $\sim10^{-5}$~Gy at \qty{100}{\nano\second} to $0.08$--$0.37$~Gy at \qty{1}{\milli\second}. Together with the growth of the radius, this raises their counts by five to six orders of magnitude, and their proximity builds up late: (c)--(e) leave isolation only after $\approx\qty{10}{\micro\second}$ (c, d) and $\approx\qty{80}{\micro\second}$ (e), (c) and (d) are accompanied in the last few hundred microseconds, and the carbon synchrotron (e), with the fewest tracks per gray, only at $\approx\qty{2}{\milli\second}$.

Both pulsed and QC irradiation lead to the same outcome by the end of the stage: every delivery but (e) is accompanied, with counts from $\langle\mu\rangle\approx1$ for (e) to $\approx10^{3}$ for (a) (Table~\ref{tab:stagemu}). In QC beams, proximity follows the ADR: at conventional rates ($\lesssim\qty{0.1}{\gray/\second}$), the stage-2 tracks of ions remain isolated and those of protons nearly so. In pulsed beams it follows the DPP, so it needs no UHDR ADR: (f) and (g) average only 10 and \qty{1}{\gray/\second}, below the $\approx\qty{40}{\gray/\second}$ usually associated with FLASH, yet their tracks are crowded, and even a conventional ADR delivered in UHDR pulses leaves electron tracks with a neighbour (Fig.~\ref{fig:Dp_vs_avgDR}, Appendix~\ref{app:uhdrIC}).

The Stage~2 timescale spans the period over which organic radicals evolve, and their recombination between neighbouring tracks is the multi-track chemistry posited by the radical--radical recombination hypothesis (Sec.~\ref{sec:modeling}). It is at this stage, then, that the DPP of pulsed beams and the ADR of QC ones determine whether that chemistry can involve more than one track.
%-------------------------------
\subsubsection*{Stage~3: long-lived products}
%----------------------------
By the end of stage~2, the track has lost the structure set by its LET: smoothed mainly by diffusion, its radii no longer depend on the radiation quality ($R_{90}\approx\qty{2.4}{\micro\metre}$ at \qty{1}{\milli\second}), and its core--halo contrast is that of a Gaussian profile (Appendix~\ref{app:trackdim}). From then on, deliveries differ only through $\Phi_\Delta$. 

Stage~3, bounded from above by \ch{H2O2}, the most mobile of the long-lived products, marks the limit of the multi-track picture. The \ch{H2O2} envelope becomes crowded in essentially the same order as the stage-2 counts, between $\approx\qty{1}{\micro\second}$ (a) and \qtyrange{3}{5}{\milli\second} (e, h); by $\approx\qty{10}{\milli\second}$, the \ch{H2O2} of a single track spans a cell nucleus (the target, Sec.~\ref{sec:trackstruct}). Beyond this point, the products of a track fill the target at a very low concentration and can no longer be distinguished from a background: overlapping tracks only add to a uniform concentration, and $\langle\mu\rangle$ reduces to the mean number of tracks crossing the nucleus within the window, a measure of the dose delivered rather than of proximity. The later evolution therefore calls for a homogeneous description of the nucleus, in terms of rate equations for mean concentrations, for which track proximity is no longer informative. 

%
%---------------------------------------------
\subsection{Implications of track proximity for multi-track chemistry modelling}
%-----------------------------------------------
\label{sec:modeling}
Two findings from Sec.~\ref{sec:stageprox} are relevant to the multi-track hypotheses outlined in the Introduction. Proximity between primary radicals is governed entirely by the delivery conditions and extends into the dense track core only for electrons, while all UHDR deliveries bring organic radicals into proximity. Both findings rely on the description of the biological medium, which is discussed last.
%--------------------------------
\subsubsection*{Intertrack interactions among primary radicals in low-LET pulses}
%-----------------------------------
For protons (except laser-driven) and ions, the geometric criterion in Sec.~\ref{sec:stageprox} is not met; therefore, inter-track reactions between primary radicals are unlikely, and single-track yields suffice as inputs for subsequent stages. Only the electron deliveries (a, f) place neighbouring tracks close to the dense core. This conclusion depends on the time window set by primary radicals' lifetime. In each model, that lifetime reflects the medium's scavenging capacity and ranges from a few nanoseconds~\cite{dkondo_effect_2025,baikalov_intertrack_2023}, consistent with indirect cellular estimates for \ch{OH^.}~\cite{roots_estimation_1975}, to hundreds of nanoseconds in the medium considered here~\cite{camazzola_including_2025}. Our stage-1 counts thus provide an upper estimate of proximity. Laser-driven sources, whose pulses are shorter than all these windows, have the same counting statistics, whereas shorter radical lifetimes would eliminate the core proximity for microsecond linac pulses.

Geometric proximity is a necessary but not sufficient condition. The studies that have evaluated intertrack chemistry for electrons~\cite{lai_modeling_2021,shin_investigation_2024,chaoui2026impact,sun_dependence_2026,baikalov_intertrack_2023} find measurable effects on radical yields and oxygen consumption only at doses per pulse of the order of 1--\qty{10}{\gray} or more, an order of magnitude or more above our thresholds, and weaker effects in the presence of oxygen or scavengers~\cite{chaoui2026impact,baikalov_intertrack_2023}. For protons, for laser-driven irradiation a slight chemical impact was observed at low LET~\cite{ramosmendez_let_dependent_2020}, while for pulsed irradiation in a cell-like composition the UHDR--conventional difference in \ ch {H2O2} was reduced from up to $81.5\%$ in water to at most $8\%$~\cite{dkondo_effect_2025}. An equivalent evaluation for electron pulses in a defined cellular medium is, to our knowledge, not yet available.

\subsubsection*{Track overlap in radical–radical recombination models}
Radical--radical recombination models~\cite{battestini_multiscale_2025,labarbe_physicochemical_2020,espinosa_radical_2022,battestini_across_2023} commonly exclude intertrack interactions among primary radicals a priori: tracks evolve independently up to $\approx\qty{1}{\micro\second}$, after which the description becomes homogeneous or domain-based~\cite{labarbe_physicochemical_2020,zou_phenomenological_2022,battestini_multiscale_2025}. Section~\ref{sec:stageprox} justifies this choice geometrically for protons and ions, but not for electrons, for which it should be verified by explicit and appropriate computation rather than simply assumed. In stage~2, proximity supports a multi-track treatment, since the organic radicals of every delivery have neighbours; for (b)--(e) and (h), however, $\langle\mu\rangle_{R_{90}}\approx1$--$50$ at the end of the stage, and the number of neighbours still varies from track to track, a discreteness that a domain-based description~\cite{battestini_multiscale_2025} can retain and a homogeneous one averages out. These models rest on their own description of the medium, which is not the scavenging capacity that sets stage~1 but the stage-2 chemistry: which organic radicals form, and how fast they self-react or are terminated (Sec.~\ref{sec:medium}). In multi-pulse deliveries, several studies attribute the dose-rate dependence to the environment left by earlier pulses rather than to tracks within a pulse, as long-lived species accumulated between pulses alter the chemistry of the next one~\cite{dkondo_integrated_2023,chaoui2026impact}. These interactions occur beyond stage~3, between homogeneous environments, where rate-equation models apply and track proximity is no longer informative (Sec.~\ref{sec:stageprox}); in a cell-like medium they should remain small, since radiolytic products stay micromolar even after \qty{10}{\gray}, against millimolar scavengers~\cite{camazzola_including_2025}.
%----------------------------
\subsubsection*{Biological medium impact on chemical scales and track overlap effects}
\label{sec:medium}
%----------------------------
%
The concentrations and reaction rates specified for the biological medium affect both stages 1 and 2. In stage~1, they determine the capacity to scavenge primary radicals, which sets the window discussed above. In stage~2, they influence organic radical chemistry, for which the kinetic parameters remain poorly constrained: several reaction channels are based on rough approximations or empirical derivations~\cite{camazzola_including_2025}, and the ratio of the peroxyl self-reaction constant to the first-order antioxidant term could be in error by more than three orders of magnitude~\cite{wardman_approaches_2022}.
The available literature does not yet establish a clear parameterization of the intracellular medium~\cite{camazzola_including_2025}, as the spread of reported peroxyl timescales illustrates. First-order peroxyl radical termination rates range from $\approx2\times10^{3}$~s$^{-1}$ in the present medium~\cite{camazzola_including_2025} to $0.5$--$2.5$~s$^{-1}$ under the tissue conditions of Ref.~\cite{battestini_multiscale_2025} and $0.0408$~s$^{-1}$ in Ref.~\cite{labarbe_physicochemical_2020}, corresponding to peroxyl lifetimes of milliseconds to tens of seconds. Even cell-like media matched for \ch{OH^.} scavenging capacity can differ in composition~\cite{dkondo_effect_2025}. 

In multitrack modeling, extending stage~2 increases $\langle\mu\rangle$ linearly with stage duration for pulsed delivery and quadratically for QC delivery (Eq.~\ref{eq:mu_stage2}, with $R_p^2\propto t$ as in Eq.~\ref{eq:app_asymptotic}). 
It therefore remains unclear whether overlap between tracks affects the chemistry of any particular molecule. In the radical--radical recombination mechanism, the evolution of \ch{R^.} and \ch{ROO^.} species is thought to depend on how multiple tracks evolve during irradiation. An organic radical can recombine with another radical at a rate that depends on the radical concentration, or it can be removed by the medium at a rate independent of that concentration. 

For \ch{R^.}, the first-order pathways are oxygen addition, which converts it into \ch{ROO^.} and repair by antioxidants. For \ch{ROO^.}, they are reaction with antioxidants, which terminates the chain, and hydrogen abstraction from RH, which forms ROOH and regenerates \ch{R^.}. 
Recombination therefore dominates only when the radical concentration exceeds the ratio of the two rate constants; the self-reaction loss $2k_\mathrm{self}[\ch{ROO^.}]^2$ exceeds a first-order loss $k_1[\ch{ROO^.}]$ above $[\ch{ROO^.}]^*=k_1/(2k_\mathrm{self})$. For \ch{ROO^.}, the species emphasized in radical--radical recombination models, the threshold $k_\mathrm{term}/k_\mathrm{self}$ is $\approx20\,\mu\mathrm{M}$ in the medium considered here ($k_\mathrm{self}=10^{8}$~M$^{-1}$\,s$^{-1}$, $k_\mathrm{term}=2\times10^{3}$~s$^{-1}$~\cite{camazzola_including_2025}). This is substantially higher than the $\lesssim1\,\mu\mathrm{M}$ reached during this stage ($\approx0.3\,\mu\mathrm{M}$ per Gy of $D_\Delta$). In contrast, the parameters used in Ref.~\cite{labarbe_physicochemical_2020} ($k_\mathrm{self}=10^{4}$~M$^{-1}$\,s$^{-1}$, $t_{1/2}=\qty{17}{\second}$) yield a threshold of $\approx2\,\mu\mathrm{M}$, with radicals persisting for seconds and accumulating to $\approx3\,\mu\mathrm{M}$ during delivery of \qty{10}{\gray}. This comparison is intentionally simplified: it uses medium-averaged concentrations despite higher local concentrations within tracks, compares fixed values rather than tracking how concentrations change during delivery, and omits reactions between different radical species. Identical deliveries can thus land far below or far above the recombination threshold depending solely on the parameters used to describe the medium. The dominant factor is the peroxyl lifetime, which varies by more than four orders of magnitude between these parameter sets.
\section{Conclusions}
In this study, we formulated a stochastic approach to examine in detail the proximity of particle tracks under conditions typical of UHDR irradiation experiments. Our framework uses Poisson random measures and incorporates the full temporal profile of beam delivery to determine the distribution and mean number of neighbouring tracks in space and time, as well as the probability that a track is isolated. The method is applied to several different temporal structures exactly reported in positive FLASH experiments. The framework starts from a stochastic-geometry approach~\cite{thompson_investigating_2023}, which assumes instantaneous delivery and is limited to the heterogeneous stage, then extends it to arbitrary beam time structures and later chemical stages, and quantifies both track overlap and clustering. It replaces the sampling of track arrivals followed by a neighbour search, to be repeated for every delivery and proximity scale, with a deterministic analytical or semi-analytical evaluation, exact for the Poisson model.

Applied to the spatio-temporal evolution of chemical tracks, the framework shows that systematic overlap during the heterogeneous stage is confined to low-LET pulsed irradiation that delivers approximately one gray within the lifetime of primary radicals. Of these, only electron pulses bring neighbouring tracks into the dense track core. Tracks of all other delivery modalities/radiation types stay largely isolated during this stage. In the following organic-radical stage, no delivery type leaves its tracks isolated, and by its end most tracks have at least one neighbour, although the timescale at which isolation ends is variable. The controlling parameter is the dose per pulse for pulsed beams and the ADR for QC beams, implying that the ADR alone does not determine track proximity. After approximately \qty{10}{\milli\second}, the track products merge into a homogeneous background at the cell nucleus scale.

Existing models of the organic radical--radical recombination mechanism rely on the assumption of independent tracks up to approximately \qty{1}{\micro\second}. However, our findings indicate that this built-in assumption holds only when tracks remain isolated; for electrons and low-LET laser-driven protons, its validity must be verified computationally. 
In the organic-radical stage, proximity supports a multi-track treatment for all UHDR deliveries, whereas once the track products have merged into the background, homogeneous rate-equation models suffice.

The main limitation of this work is that the analysis is purely geometric. Although spatio-temporal proximity is a prerequisite for intertrack interactions, geometric overlap alone does not imply that intertrack chemistry occurs. This might be one reason why, e.g., for electrons, chemical effects have been reported only at doses per pulse at least ten times larger than the proximity thresholds found here. Moreover, the biological medium has a crucial role and governs both the time windows over which tracks can overlap, through radical lifetimes, and the extent of any resulting chemistry, through its molecular composition and reaction kinetics, which remain poorly characterised. Since the medium considered here lies at the upper end of reported primary-radical lifetimes, the heterogeneous-stage counts are an upper estimate.

A natural extension of this work is to replace purely geometric overlap with a chemistry-informed kernel encoding diffusion ranges and reaction radii, so that the model addresses chemically effective interactions rather than geometric proximity alone. In parallel, treating LET as a stochastic variable would enable the framework to be applied to physical dosimetry, identifying the radius of the detector's sensitive-volume radius and its resolving time as the relevant spatial and temporal proximity scales.
%
%
%---------------
\section*{Acknowledgements and funding}
%-----------------------------
This work was partly funded by the National Institute for Nuclear Physics (INFN) within the MIRO (MInibeam RadiOtherapy) and MiRaClE (Minibeam Radiotherapy Clinical Exploitation) and FRIDA research projects. The authors also acknowledge funding the European Union—Next Generation EU, Mission 4 Component 2  ECS00000017  Tuscany Health Ecosystem—THE project (Spoke1 "Advanced Radiotherapies and Diagnostics in Oncology")

%-------------------------------------------
\bibliographystyle{unsrt}  
\bibliography{references}  %%% Remove comment to use the external .bib file (using bibtex).

\newpage
\appendix
\section{Poisson Random Measures properties}\label{app:prm}
Conditional on a track at $(x,t)$, the other tracks form a PRM with the same mean measure $\nu$ (Slivnyak--Mecke theorem~\cite{LastPenrose2017}): since counts in disjoint regions are independent, the event that a track lies at $(x,t)$ carries no information on the rest of the process. If each of the other tracks is then retained independently with probability $K\big((x,t),(x',t')\big)$, the retained tracks form a PRM with mean measure $K\big((x,t),(x',t')\big)\,\nu(\mathrm{d}x',\mathrm{d}t')$ (thinning theorem~\cite{LastPenrose2017}); the number of neighbours is thus Poisson distributed Pr$(k; \mu) = \mu^k e^{-\mu}/k!$ with mean $\mu(x,t)$ as in Eq.~\eqref{eq:mu-general}, and the probability of having no neighbours is $P_{\mathrm{iso}}(x,t) = e^{-\mu(x,t)}$. For the threshold kernel of Eq.~\eqref{eq:threshold-kernel}, $K$ is an indicator, and the number of neighbours is simply the number of tracks in the cylinder of radius $\Delta_R$ and and temporal half-width $\Delta_T$ around the reference track, which is Poisson by definition of the PRM.

%--------------------------------
\section{Autocorrelation integrals and isolation probabilities}
\label{app:overlap}
\subsection{General reduction}
For the threshold kernel, combining Eqs.~\eqref{eq:qmean} and~\eqref{eq:mu-threshold},
\begin{equation}
\langle N_{\Delta} \rangle
= \frac{1}{\lambda^* T_I}\int_0^{T_I}\!\!\int_0^{T_I}
\lambda(t)\,\lambda(t')\,\mathds{1}_{\{|t-t'|\le \Delta_T\}}\,\mathrm{d}t\,\mathrm{d}t'
= \frac{1}{\lambda^* T_I}\int_{-\Delta_T}^{\Delta_T} R_{\lambda}(u)\,\mathrm{d}u,
\label{eq:app-general}
\end{equation}
where $R_{\lambda}(u) = \int \lambda(t)\lambda(t+u)\,\mathrm{d}t$ is the time autocorrelation of the intensity. Each beam structure enters only through $R_\lambda$.

\subsection{Continuous beam}
For $\lambda\equiv\lambda^*$ on $[0,T_I]$, $R_\lambda(u) = (\lambda^*)^2 (T_I-|u|)$ for $|u|\le T_I$, hence for $\Delta_T \le T_I/2$
\begin{equation}
\langle N_{\Delta}\rangle
= \frac{(\lambda^*)^2}{\lambda^* T_I}\int_{-\Delta_T}^{\Delta_T}(T_I-|u|)\,\mathrm{d}u
= \frac{\lambda^*}{T_I}\big(2\Delta_T T_I - \Delta_T^2\big),
\end{equation}
which is the first row of Eq.~\eqref{eq:mean-temporal-count}.

\subsection{Macro-pulsed beam}
\begin{figure}
    \centering
    \includegraphics[width=1\linewidth]{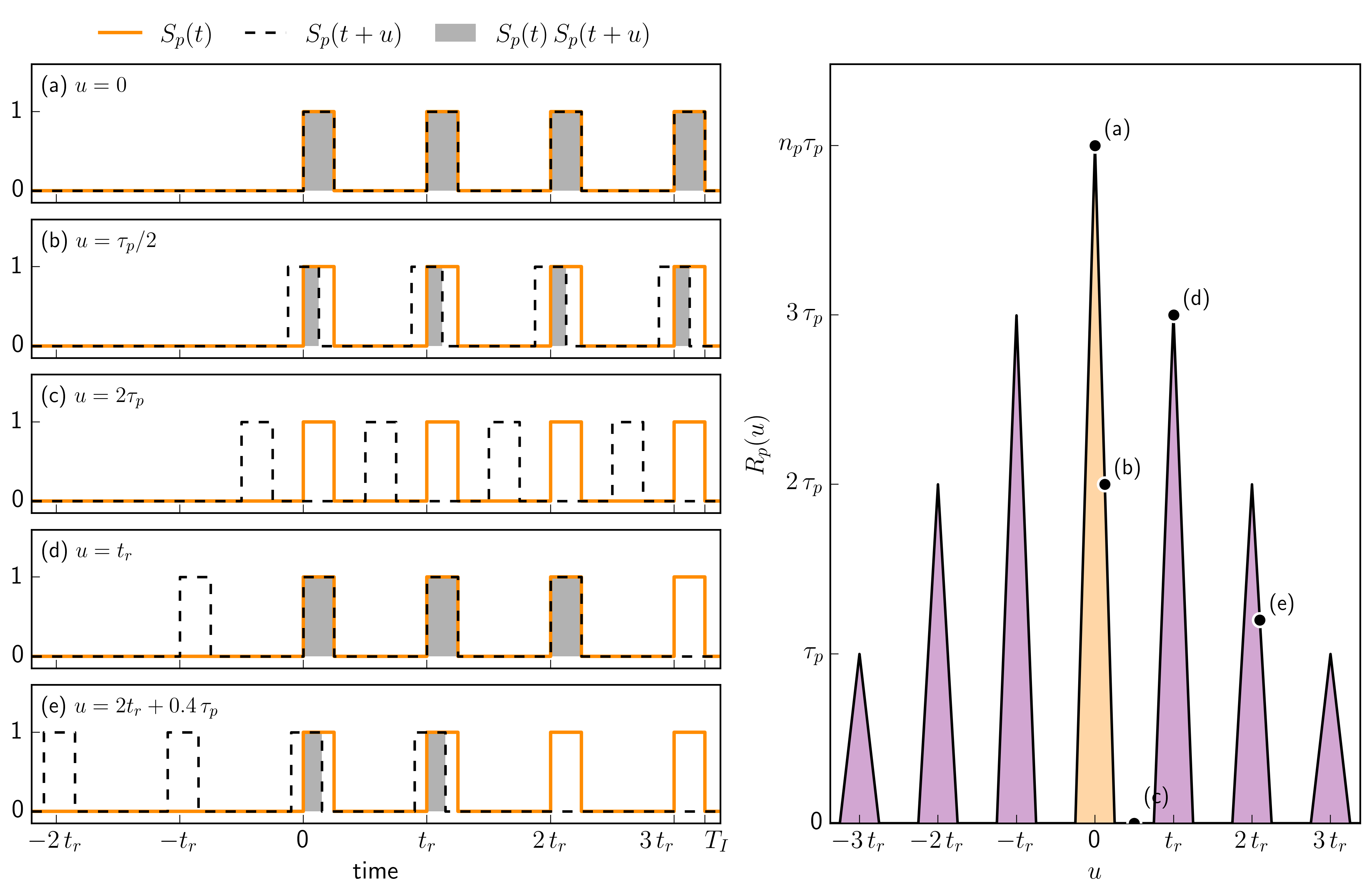}
    \caption{Autocorrelation of the macro-pulse train, Eq.~\eqref{eq:app-Rp}, for $n_p=4$ pulses. Panels (a)--(e): the train $S_p(t)$ and its copy shifted by the lag $u$, $S_p(t+u)$, at increasing $u$; the grey area is their overlap, whose total is $R_p(u)$. Right: $R_p(u)$, a sum of triangles of half-width $\tau_p$ centred at $u=kt_r$ with heights $(n_p-|k|)\,\tau_p$, with markers at the lags of panels (a)--(e). The central triangle ($k=0$, orange) collects pairs of arrivals within the same pulse; the lateral ones ($k\neq0$, violet) collect pairs from pulses $|k|$ periods apart. $\tau_p$ and $t_r$ are not to scale.}
    \label{fig:autocorrTriang}
\end{figure}

\begin{figure}
    \centering
    \includegraphics[width=1\linewidth]{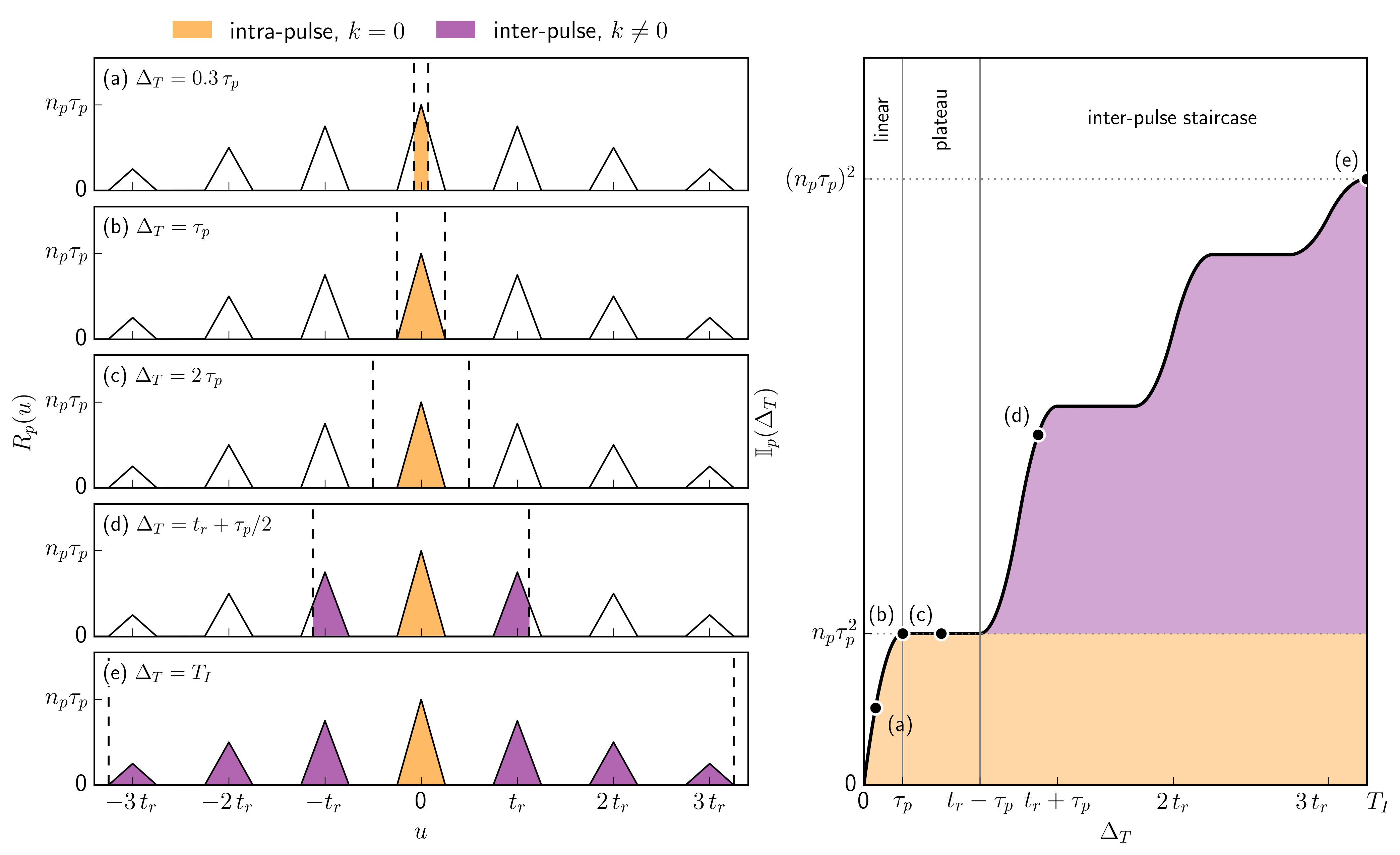}
    \caption{Integral of the macro-pulse autocorrelation, $\mathbb{I}_p(\Delta_T)$ of Eq.~\eqref{eq:IImacro}, for the train of Fig.~\ref{fig:autocorrTriang} ($n_p=4$, $T_I=3t_r+\tau_p$). Panels (a)--(e): $R_p(u)$ with the integration window $[-\Delta_T,\Delta_T]$ shaded, for $\Delta_T$ increasing from $0$ to $T_I$. Right: $\mathbb{I}_p$ versus $\Delta_T$, with markers at the values of panels (a)--(e). The first rise, $n_p(2\tau_p\Delta_T-\Delta_T^2)$, and its plateau $n_p\tau_p^2$ (orange) are the intra-pulse contribution, Eq.~\eqref{eq:app-Ip}; each later rise (violet), centred at $\Delta_T=kt_r$, adds $2(n_p-k)\tau_p^2$ from pairs of pulses $k$ periods apart. At $\Delta_T=T_I$ the integral reaches $(n_p\tau_p)^2$, for which Eq.~\eqref{eq:mean-temporal-count} gives $\langle N_\Delta\rangle=\lambda^*T_I=N$.} 
    \label{fig:fromRtoII}
\end{figure}

With $\lambda = \lambda_p S_p$ and $\lambda_p = \tfrac{T_I}{n_p\tau_p}\lambda^*$, Eq.~\eqref{eq:app-general} gives $\langle N_\Delta\rangle = \big(\tfrac{T_I}{n_p\tau_p}\big)^2 \tfrac{\lambda^*}{T_I}\,\mathbb{I}_p(\Delta_T)$ with
\begin{equation}
\mathbb{I}_p(\Delta_T) = \int_{-\Delta_T}^{\Delta_T} R_p(u)\,\mathrm{d}u,
\qquad
R_p(u) = \int S_p(t)\,S_p(t+u)\,\mathrm{d}t .
\label{eq:IImacro}
\end{equation}
For a train of $n_p$ rectangular pulses of width $\tau_p$ and period $t_r$, the autocorrelation is a sum of triangles,
\begin{equation}
R_p(u) = \sum_{k=-(n_p-1)}^{n_p-1} (n_p-|k|)\; \Lambda_{\tau_p}(u-kt_r),
\qquad
\Lambda_{\tau_p}(v) := \max(0,\,\tau_p-|v|),
\label{eq:app-Rp}
\end{equation}
since pulses whose starts differ by $kt_r$ overlap over a triangular profile, and there are $n_p-|k|$ such pair, as shown in Fig.~\ref{fig:autocorrTriang}. In the practically relevant regime $\Delta_T \le t_r-\tau_p$ (coincidence window not bridging distinct pulses) only $k=0$ contributes:
\begin{equation}
\mathbb{I}_p(\Delta_T) =
\begin{cases}
n_p\big(2\tau_p\Delta_T - \Delta_T^2\big), & \Delta_T \le \tau_p,\\[4pt]
n_p\,\tau_p^2, & \tau_p \le \Delta_T \le t_r-\tau_p.
\end{cases}
\label{eq:app-Ip}
\end{equation}
The second line expresses saturation: the window contains entire pulses. For larger $\Delta_T$, the terms $k\ne 0$ in Eq.~\eqref{eq:app-Rp} are included by integrating the corresponding shifted triangles over $[-\Delta_T,\Delta_T]$ (Fig.~\ref{fig:fromRtoII}).
%
%-----------------
%
%
\subsection{Macro + RF micro-structured beam}
With $\lambda = \lambda_\mu S_\mu$ and $\lambda_\mu = \tfrac{T_I}{n_p n_\mu \tau_\mu}\lambda^*$, Eq.~\eqref{eq:app-general} gives the prefactor of the third row of Eq.~\eqref{eq:mean-temporal-count}, with $\mathbb{I}_\mu(\Delta_T) = \int_{-\Delta_T}^{\Delta_T} R_{\mu}(u)\,\mathrm{d}u$ and $R_\mu$ the autocorrelation of $S_\mu$. The bunches start at $kt_r + jt_\mu$, $k=0,\dots,n_p-1$, $j=0,\dots,n_\mu-1$, and pairs of bunches whose starts differ by $nt_r+mt_\mu$ occur $(n_p-|n|)(n_\mu-|m|)$ times, so that
\begin{equation}
R_{\mu}(u) = \sum_{n=-(n_p-1)}^{n_p-1}\;\sum_{m=-(n_\mu-1)}^{n_\mu-1} (n_p-|n|)(n_\mu - |m|)\; \mathcal{A}(u - n t_r - m t_\mu),
\qquad
\mathcal{A}(v) = \int \varphi(t)\,\varphi(t+v)\,\mathrm{d}t ,
\label{eq:app-Rmu}
\end{equation}
where $\mathcal{A}$ is the autocorrelation of a single bunch. Integrating term by term,
\begin{equation}
\mathbb{I}_\mu(\Delta_T) = \sum_{n,m} (n_p-|n|)(n_\mu - |m|)\,\Big[\mathcal{H}(\Delta_T - \ell_{nm}) + \mathcal{H}(\Delta_T + \ell_{nm})\Big],
\qquad \ell_{nm} = n t_r + m t_\mu,
\label{eq:app-Imu-exact}
\end{equation}
with $\mathcal{H}(x)=\int_0^x\mathcal{A}(v)\,\mathrm{d}v$, odd in $x$. Both are in closed form. For the rectangular bunch, $\mathcal{A}(v)=(\tau_\mu-|v|)_+$ and $\mathcal{H}(x)=\mathrm{sgn}(x)\,(\tau_\mu r - r^2/2)$ with $r=\min(|x|,\tau_\mu)$, the bunch-level analogue of Eq.~\eqref{eq:app-Rp}. For the $\sin^2$ bunch, for $|v|\le 2\tau_\mu$ and with $r=\min(|x|,2\tau_\mu)$,
\begin{align}
\mathcal{A}(v) &= \frac14\Big[(2\tau_\mu - |v|)\Big(1 + \tfrac{1}{2}\cos\tfrac{\pi v}{\tau_\mu}\Big)
+ \frac{3\tau_\mu}{2\pi}\,\sin\frac{\pi |v|}{\tau_\mu}\Big],
\label{eq:app-A}\\
\mathcal{H}(x) &= \frac{\mathrm{sgn}(x)}{4}\Big[2\tau_\mu r - \frac{r^2}{2} + \frac{\tau_\mu}{2\pi}(2\tau_\mu - r)\sin\frac{\pi r}{\tau_\mu} + \frac{2\tau_\mu^2}{\pi^2}\Big(1-\cos\frac{\pi r}{\tau_\mu}\Big)\Big],
\label{eq:app-H}
\end{align}
and $\mathcal{A}(v)=0$ for $|v|>2\tau_\mu$. Two checks hold for both shapes: $\int\mathcal{A} = 2\mathcal{H}(\infty) = \tau_\mu^2 = (\int\varphi)^2$, so whole-bunch contributions are shape independent, as required by dose preservation; and $\mathcal{A}(0)=\int\varphi^2 = \kappa\,\tau_\mu$, with $\kappa=1$ (rectangular) and $\kappa=3/4$ ($\sin^2$). Consequently, for $\Delta_T \le t_r-\tau_p$ (pairs within the same macro-pulse),
\begin{equation}
\mathbb{I}_\mu(\Delta_T) \approx
\begin{cases}
2\kappa\, n_p n_\mu\, \tau_\mu\, \Delta_T, & \Delta_T \ll \tau_\mu,\\[4pt]
n_p n_\mu\, \tau_\mu^2, & b_\mu \le \Delta_T \le t_\mu - b_\mu,\\[4pt]
n_p\,\tau_\mu^2 \displaystyle\sum_{|m|\le \Delta_T/t_\mu} (n_\mu-|m|), & \Delta_T \gg b_\mu,
\end{cases}
\label{eq:app-Imu}
\end{equation}
where the first line uses $\mathcal{A}(v)\approx\mathcal{A}(0)$, the second is the single-bunch plateau (present only if $t_\mu\ge 2b_\mu$, i.e.\ it disappears for the contiguous $\sin^2$ train at $\mathrm{DC}=1/2$), and the last counts the bunch pairs whose offset $mt_\mu$ falls inside the window, each contributing its saturated integral $\tau_\mu^2$. Exact values at any $\Delta_T$ follow from Eq.~\eqref{eq:app-Imu-exact}.
\begin{figure}
    \centering
    \includegraphics[width=1\linewidth]{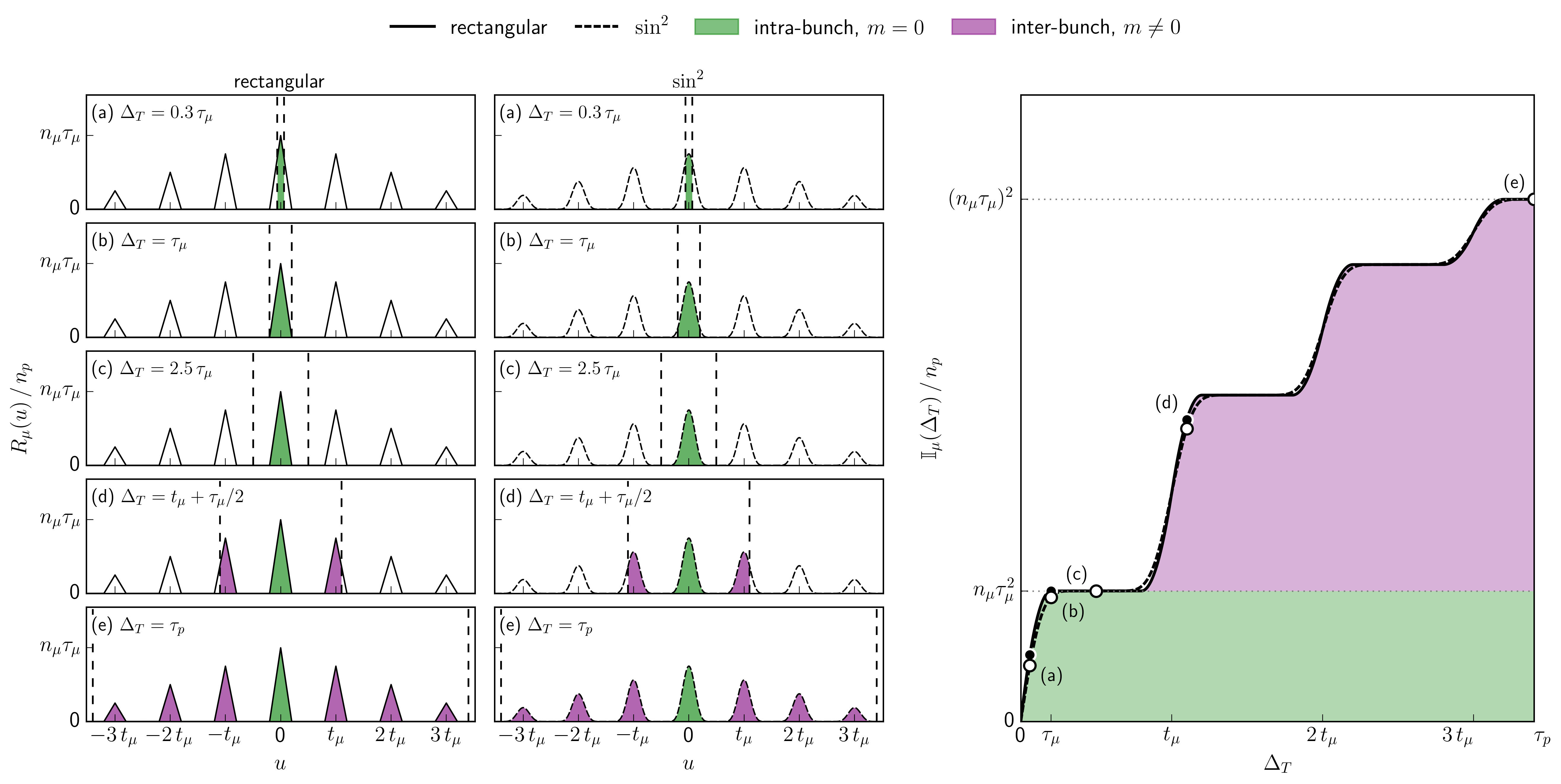}
    \caption{Integral of the bunch-train autocorrelation, $\mathbb{I}_\mu(\Delta_T)$ of Eq.~\eqref{eq:app-Imu-exact}, for a single macro-pulse ($n_p=1$) of $n_\mu=4$ bunches. Panels (a)--(e): $R_\mu(u)$ with the window $[-\Delta_T,\Delta_T]$ shaded, for $\Delta_T$ increasing from $0$ to $\tau_p$, for rectangular bunches (left column, $\tau_p=3t_\mu+\tau_\mu$) and $\sin^2$ bunches (centre column, $\tau_p=3t_\mu+2\tau_\mu$) of equal FWHM $\tau_\mu$, hence equal area. Right: $\mathbb{I}_\mu$ versus $\Delta_T$ for rectangular (solid) and $\sin^2$ (dashed) bunches, with markers at the values of panels (a)--(e). The first rise and plateau (green) are the intra-bunch contribution, $n_\mu\tau_\mu^2$ at saturation; each later rise (violet) adds pairs of bunches $m$ RF periods apart within the same macro-pulse. The two shapes differ only along the rises: the initial slopes are in the ratio $\kappa=3/4$, while plateau values and the final value $(n_\mu\tau_\mu)^2$ do not depend on the shape (Eq.~\eqref{eq:app-Imu}).} 
    \label{fig:app_conmu}
\end{figure}
\subsection{Track-averaged isolation probabilities}
For any beam structure, Eq.~\eqref{eq:avg-isolation} holds with $N_\Delta(t) = \int \mathds{1}_{\{|t'-t|\le\Delta_T\}}\lambda(t')\,\mathrm{d}t'$. All structures of Eq.~\eqref{eq:lambda-temporal-structures} are built from beam-on blocks, so we first treat a single block and then assemble the three cases.

\paragraph{Single beam-on block.}
Let tracks arrive at constant intensity $\lambda_b$ during a block $[0,\tau]$, and let $\Delta_T$ be short enough that no window centred inside the block reaches another block. Then $N_\Delta(t)=\lambda_b\,\ell(t)$, where $\ell(t)=\min(t+\Delta_T,\tau)-\max(t-\Delta_T,0)$ is the part of the window that overlaps the block. With $C_b=\lambda_b\Delta_R^2/R^2$, the track average over the block, $P_\square=\tau^{-1}\int_0^\tau e^{-C_b\ell(t)}\,\mathrm{d}t$, is
\begin{equation}
P_\square(\Delta_T;\tau,C_b)=
\begin{cases}
\displaystyle \frac{(\tau-2\Delta_T)\,e^{-2C_b\Delta_T}}{\tau}
+ \frac{2}{\tau C_b}\,e^{-C_b\Delta_T}\big(1-e^{-C_b\Delta_T}\big), & \Delta_T\le \tau/2,\\[12pt]
\displaystyle \frac{(2\Delta_T-\tau)\,e^{-C_b\tau}}{\tau}
+ \frac{2}{\tau C_b}\big(e^{-C_b\Delta_T}-e^{-C_b\tau}\big), & \tau/2\le\Delta_T\le \tau,\\[12pt]
e^{-C_b\tau}, & \Delta_T\ge\tau .
\end{cases}
\label{eq:app-Pbox}
\end{equation}
In the first regime each window is truncated by at most one block edge: for $t\in[\Delta_T,\tau-\Delta_T]$, $\ell=2\Delta_T$, and each of the two edge intervals of length $\Delta_T$ contributes $\int_0^{\Delta_T} e^{-C_b(t+\Delta_T)}\,\mathrm{d}t = C_b^{-1}e^{-C_b\Delta_T}(1-e^{-C_b\Delta_T})$. In the second, windows centred in $[\tau-\Delta_T,\Delta_T]$ contain the whole block ($\ell=\tau$), while the two edge intervals, now of length $\tau-\Delta_T$, keep $\ell=t+\Delta_T$ and its mirror image. In the third, every window contains the whole block. The branches join continuously at $\Delta_T=\tau/2$ and $\Delta_T=\tau$.

\paragraph{Continuous beam.}
With $\lambda_b=\lambda^*$ and $\tau=T_I$, $\langle P_{\mathrm{iso}}\rangle = P_\square(\Delta_T;T_I,C)$ for every $\Delta_T$. The first branch is Eq.~\eqref{eq:avg-isolation-continuous}; the third gives the ceiling $e^{-CT_I}=\exp\{-\pi\Delta_R^2\varrho D/\mathrm{LET}\}$, reached when every window spans the whole delivery.

\paragraph{Macro-pulsed beam.}
For $\Delta_T\le t_r-\tau_p$, no window centred in a pulse reaches the previous or the next one, so all $n_p$ pulses are equivalent. Since $n_p\lambda_p/(\lambda^*T_I)=1/\tau_p$, the track average reduces to a single block,
\begin{equation}
\langle P_{\mathrm{iso}}\rangle = P_\square(\Delta_T;\tau_p,C_p),
\qquad C_p=\lambda_p\frac{\Delta_R^2}{R^2}=\frac{T_I}{n_p\tau_p}\,C,
\qquad \Delta_T\le t_r-\tau_p ,
\label{eq:app-piso-macro}
\end{equation}
which for $\Delta_T\le\tau_p/2$ is the continuous-beam expression evaluated at the intra-pulse scale. For $\tau_p\le\Delta_T\le t_r-\tau_p$, the window around every track contains its whole pulse and nothing else, so $N_\Delta(t)=\lambda_p\tau_p$ is the same for all tracks and
\begin{equation}
\langle P_{\mathrm{iso}}\rangle = e^{-C_p\tau_p} = \exp\Big\{-\frac{\pi\Delta_R^2\,\varrho\,DPP}{\mathrm{LET}}\Big\},
\qquad \tau_p\le\Delta_T\le t_r-\tau_p ,
\label{eq:app-piso-plateau}
\end{equation}
the void probability of the tracks of a single pulse, set by the DPP alone (Sec.~\ref{sec:irrscales}). Because $\mu$ is then the same for every track, this value equals $e^{-\langle\mu\rangle}$ exactly. In all other regimes Jensen's inequality gives $\langle P_{\mathrm{iso}}\rangle\ge e^{-\langle\mu\rangle}$, the difference coming from tracks near pulse edges, which have fewer neighbours. For $\Delta_T> t_r-\tau_p$ the windows reach adjacent pulses, the first and last pulses differ from the others, and $\langle P_{\mathrm{iso}}\rangle$ follows from Eq.~\eqref{eq:app-piso-micro} below with one rectangular bunch of width $\tau_p$ per period $t_r$ ($n_\mu=1$, $\varphi=\varphi_{\rm rect}$, $\tau_\mu\to\tau_p$).

\paragraph{Macro + RF micro-structured beam.}
With $\lambda=\lambda_\mu S_\mu$, $N_\Delta(t) = \lambda_\mu L(t)$, where
\begin{equation}
L(t) = \int_{t-\Delta_T}^{t+\Delta_T} S_\mu(t')\,\mathrm{d}t' = \Psi(t+\Delta_T) - \Psi(t-\Delta_T),
\qquad
\Psi(x) = \int_{-\infty}^{x} S_\mu(t')\,\mathrm{d}t' = \sum_{k=0}^{n_p-1}\sum_{j=0}^{n_\mu-1}\bar\varphi\big(x-kt_r-jt_\mu\big),
\label{eq:app-Lmu}
\end{equation}
and $\bar\varphi(x)=\int_0^x\varphi(t')\,\mathrm{d}t'$ is the cumulative bunch profile: $\bar\varphi=0$ for $x\le0$, $\bar\varphi=\tau_\mu$ for $x\ge b_\mu$, and in between $\bar\varphi_{\rm rect}(x)=x$ and $\bar\varphi_{\sin}(x)=x/2-(\tau_\mu/2\pi)\sin(\pi x/\tau_\mu)$. Only bunches that start before $x$ contribute to $\Psi(x)$, and all but the last of them are complete, so $L(t)$ is exact and piecewise elementary. Splitting the integral of Eq.~\eqref{eq:avg-isolation} over the bunch supports gives
\begin{equation}
\langle P_{\mathrm{iso}}\rangle
= \frac{\lambda_\mu}{\lambda^* T_I}\sum_{k=0}^{n_p-1}\sum_{j=0}^{n_\mu-1} \int_{0}^{b_\mu} \varphi(u)\,
\exp\!\big\{-C_\mu\, L(kt_r+jt_\mu+u)\big\}\,\mathrm{d}u ,
\qquad C_\mu=\lambda_\mu\frac{\Delta_R^2}{R^2},
\label{eq:app-piso-micro}
\end{equation}
which is exact for every $\Delta_T$ and both bunch shapes, and equals one at $\Delta_T=0$, since $\lambda_\mu n_pn_\mu\tau_\mu=\lambda^*T_I$. The evaluation is inexpensive: for $\Delta_T\le t_r-\tau_p$ all macro-pulses are equivalent and the sum over $k$ reduces to a factor $n_p$, and within a pulse all bunches farther than $\Delta_T+b_\mu$ from both pulse edges give the same integral, so only $\mathcal{O}\big((\Delta_T+b_\mu)/t_\mu\big)$ distinct one-dimensional integrals have to be computed numerically. Four limits are available in closed form.
(i) For rectangular bunches and $\Delta_T\le t_\mu-\tau_\mu$, no window reaches a second bunch, and $\langle P_{\mathrm{iso}}\rangle=P_\square(\Delta_T;\tau_\mu,C_\mu)$, i.e.\ Eq.~\eqref{eq:app-Pbox} at the bunch scale.
(ii) For both shapes, in the regime $b_\mu\le\Delta_T\le t_\mu-b_\mu$, which exists only if $t_\mu\ge2b_\mu$ ($\mathrm{DC}\le1/2$ for rectangular and $\mathrm{DC}\le1/4$ for $\sin^2$ bunches), every window contains exactly one whole bunch, and
\begin{equation}
\langle P_{\mathrm{iso}}\rangle = e^{-C_\mu\tau_\mu} = \exp\Big\{-\frac{\pi\Delta_R^2\,\varrho\,DPP}{n_\mu\,\mathrm{LET}}\Big\},
\qquad b_\mu\le\Delta_T\le t_\mu-b_\mu ,
\label{eq:app-piso-bunch}
\end{equation}
the single-bunch analogue of Eq.~\eqref{eq:app-piso-plateau}, independent of the bunch shape.
(iii) For $\Delta_T\ll\tau_\mu$, $\langle P_{\mathrm{iso}}\rangle\simeq1-2\kappa\,C_\mu\Delta_T$, with $\kappa$ as in Eq.~\eqref{eq:app-Imu}: $\kappa\lambda_\mu$ is the intensity seen on average by a track inside a bunch, equal to the peak $\lambda_\mu$ for the rectangular bunch and to $3\lambda_\mu/4$ for the $\sin^2$ bunch.
(iv) For $\Delta_T\gg t_\mu$, the window averages over many RF periods, $L(t)\simeq(\tau_\mu/t_\mu)\,\ell(t)$ with $\ell$ the overlap of the window with the macro-pulse, and $\langle P_{\mathrm{iso}}\rangle$ approaches the macro-pulsed result, Eq.~\eqref{eq:app-piso-macro}, with relative corrections of order $t_\mu/\Delta_T$.
\section{Validation against Monte Carlo simulations}
\begin{figure}
    \centering
    \includegraphics[width=\linewidth]{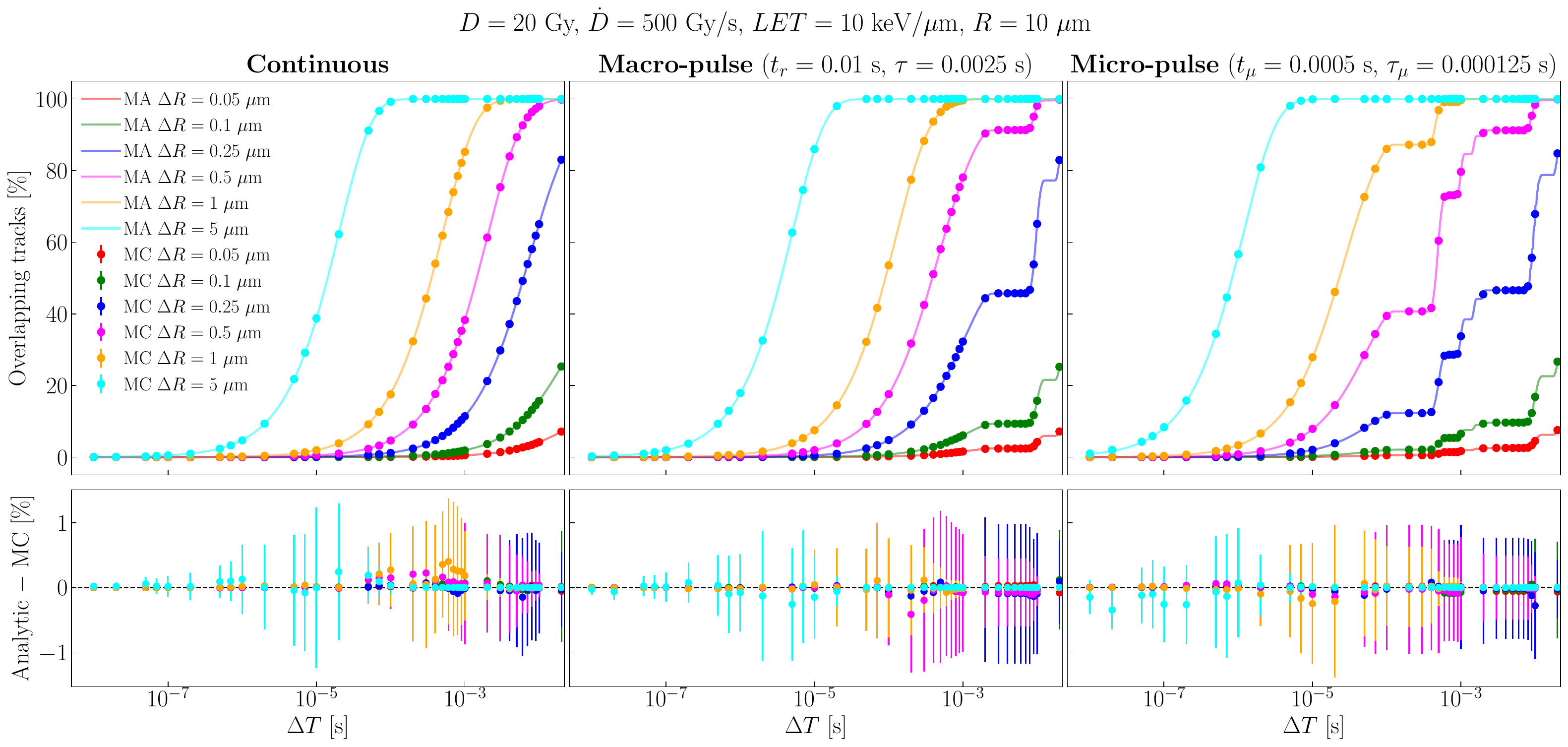}
    \caption{Comparison of the analytical model (solid lines) against MC simulations (scatter plots) for the ratio of overlapping tracks across continuous, macropulse, and micropulse beam structures. Calculations were performed using fixed irradiation parameters ($D$, $\langle \dot{D} \rangle$, LET, and $R$) while systematically varying the temporal ($\Delta_T$) and spatial ($\Delta_X$) proxymity parameters. Top row: Percentage of overlapping tracks (corresponding to $P_{\text{iso}}$ in the analytical model). Bottom row: Percentage point difference between the analytical model and MC results.}  
    \label{fig:val_MC-MA}
\end{figure}

Figure \ref{fig:val_MC-MA} validates the analytical model derived within the PRM framework through direct comparison with MC simulations. Since the MC calculations sample track arrivals directly from the model's spatiotemporal intensity laws, this comparison verifies the consistency of the derived track coincidence and isolation formulas. The near-perfect agreement observed for the continuous, macropulse, and micropulse cases confirms that the analytical expressions reproduce exactly the statistics implied by the model assumptions. Overall, these results confirm the mathematical integrity of the analytical model and its capacity to faithfully capture diverse temporal beam structures across continuous, macro-, and micro-pulsed regimes.
\section{Track dimension}
\label{app:trackdim}
We assume that after \SI{10}{\micro\second} (1) consumption is pseudo-first order, with a specific loss rate $k(t)=-\dot M/M$, $M$ being the number of molecules, independent of position; (2) there is no production, or production only from a parent sharing the same diffusion coefficient $d$; and (3) the medium is unbounded and invariant along the track axis. 
Such assumptions are respected for most of the species that characterize the chemical system after \SI{10}{\micro\second}: \ch{H_2O_2}, \ch{HO^._2} and \ch{O^{.-}_2} are constant until \SI{100}{\milli\second} hence characterized only by diffusion, \ch{X^./HS^-} are stable (by definition) after  \SI{0.1}{\micro\second}, \ch{R^.} and \ch{ROO^.} are varying a lot but their evolution is dictated by reactions 
%-----------------------
\begin{equation}
    \begin{aligned}
    \ch{R^. + O_2}  & \ch{-> ROO^.}   & k & = \SI{2.3e8}{\cubic\deci\metre\per\mole\per\second}, \\
    \ch{ROO^. + RH} & \ch{-> ROOH + R^.} & k & = \SI{5e5}{\cubic\deci\metre\per\mole\per\second}, \\
    \ch{R^. + XSH}  & \ch{-> RH + XS^.}   & k & = \SI{5e6}{\cubic\deci\metre\per\mole\per\second}, \\
    \ch{ROO^. + XSH} & \ch{-> ROOH + XS^.} & k & = \SI{5e5}{\cubic\deci\metre\per\mole\per\second}.
\end{aligned}
\label{eq:R-ROOchain}
\end{equation}
%-----------------------
Where \ch{R^.} is generated from \ch{ROO^.} that has the same diffusion coefficient and both are scavenged by \ch{O_2} and \ch{XSH}. \ch{ROOH} and \ch{XS^.} are generated only by species with the same (or similar for \ch{XS^.}) diffusion coefficient. 

\begin{figure}
    \centering
    \includegraphics[width=1\linewidth]{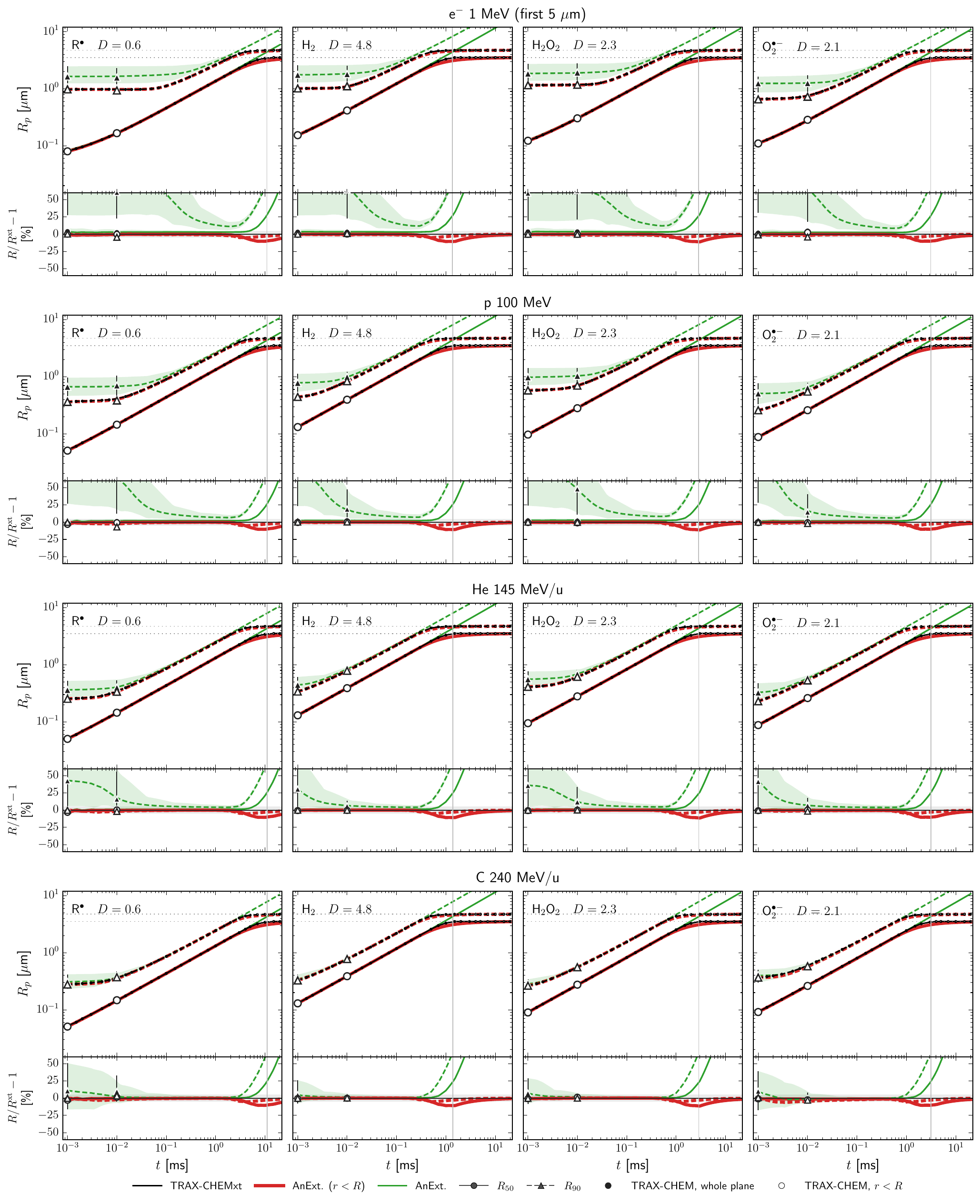}
    \caption{Comparison of the 50th (dashed lines) and 90th (solid lines) quantiles for four chemical species, \ch{R^.}, \ch{H_2}, \ch{H_2O_2}, and \ch{O^{.-}_2}, from \SI{1}{\micro\second} to \SI{20}{\milli\second}. TRAX-CHEM results appear as scatter points, TRAX-CHEMxt results in black, and analytical results (AnExt.) in red and green. Red denotes species quantiles within $R$, the dimension of the domain in which TRAX-CHEMxt runs as an ODE, while green denotes quantiles for the full species distribution. Error bars on the analytical quantiles for the full distribution indicate the $68$\% confidence interval. Each row corresponds to a distinct radiation quality, and every plot shows the relative error of the quantile compared with the TRAX-CHEMxt simulations.}
    \label{fig:app_anprop}
\end{figure}

Since a quantile is defined by an enclosed fraction and is therefore a property of $f$ alone, $k(t)$ never has to be known in order to propagate the geometry. The Green function of the diffusion equation is an isotropic Gaussian, so for any initial shape the evolution is exactly a convolution, $f(\cdot,t)=G_s*f(\cdot,t_0)$ with $s^{2}=2d(t-t_0)$: each molecule takes an independent Gaussian step of per-axis width $s$. Applied to the MC output, this has a closed form: the radius $r_i$ of a molecule position $\mathbf{x}_i$ is Rice distributed, so $|\mathbf{x}|^{2}/s^{2}$ follows a non-central $\chi^{2}$ with two degrees of freedom and non-centrality parameter $r_i^{2}/s^{2}$, giving
\begin{equation}
    F(r,t)=\frac{1}{N}\sum_{i=1}^{N}
    \Pr\!\left[\chi'^{2}_{2}\!\left(\tfrac{r_i^{2}}{s^{2}}\right)
    \le \tfrac{r^{2}}{s^{2}}\right]
    ,
    \qquad R_p(t)=F^{-1}(p).
    \label{eq:app_methodC}
\end{equation}
Equation~\eqref{eq:app_methodC} involves no fitted parameter and no binning of the MC output, and is exact whenever (1)-(3) hold. 
We evaluated these assumptions by advancing the \SI{1}{\micro\second} snapshot in time using Eq.~\eqref{eq:app_methodC} and then comparing the result with the independently simulated \SI{10}{\micro\second} snapshot. 
Figure~\ref{fig:app_anprop} compares the amounts of different chemical species from \SI{1}{\micro\second} to \SI{10}{\milli\second} for each radiation quality. The analytical predictions and the MC estimates agree across quantiles, with the analytical values consistently falling within the $68$\% confidence intervals of the MC estimates, regardless of radiation quality. Overall, the analytical extrapolation of species concentrations agrees with the TRAX-CHEMxt results once the finite simulation domain is accounted for, a correction that is particularly noticeable for low-LET radiation. For low-LET radiation, discrepancies appear after the first microsecond because some energy is deposited outside the domain. On millisecond timescales, further discrepancies arise as species diffuse beyond the TRAX-CHEMxt domain and the quantiles predicted by the rate equations plateau.

%
%------
%------

Two distinct regimes then emerge. For $s\lesssim\langle r^2\rangle^{1/2}$, the early-time track structure still controls the profile and the LET dependence of the radii is preserved; once $s$ becomes dominant, $F$ approaches $1-\exp(-r^{2}/2s^{2})$ and
\begin{equation}
    R_p(t)\;\longrightarrow\;\sqrt{2\,c_p\,d\,t}\,,
    \qquad c_p=2\ln\!\frac{1}{1-p}\,,
    \label{eq:app_asymptotic}
\end{equation}
i.e.\ $c_{50}=1.39$, $c_{80}=3.22$, $c_{90}=4.61$. Past $\sim\!\SI{0.1}{\milli\second}$, the anchor contributes less than a tenth of $R_p^{2}$, so late radii scale as $\sqrt{D}$, memory of the radiation quality is lost, and the dominant systematic shifts from track structure to the diffusion coefficient of the carrier molecule. 
%
%----------------------
\section{UHDR Irradiation conditions}
\begin{figure}
    \centering
    \includegraphics[width=0.48\linewidth]{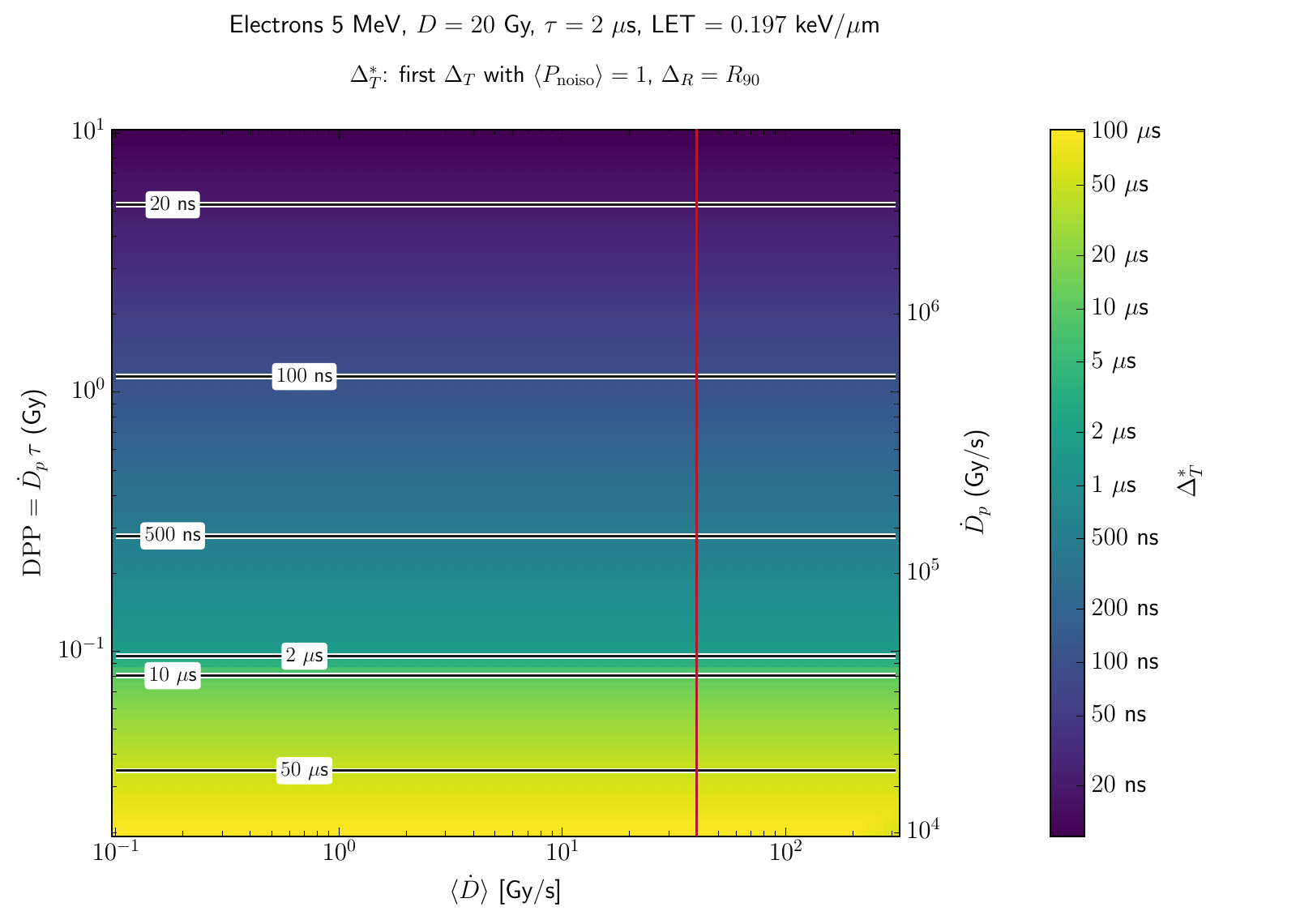} \quad
    \includegraphics[width=0.48\linewidth]{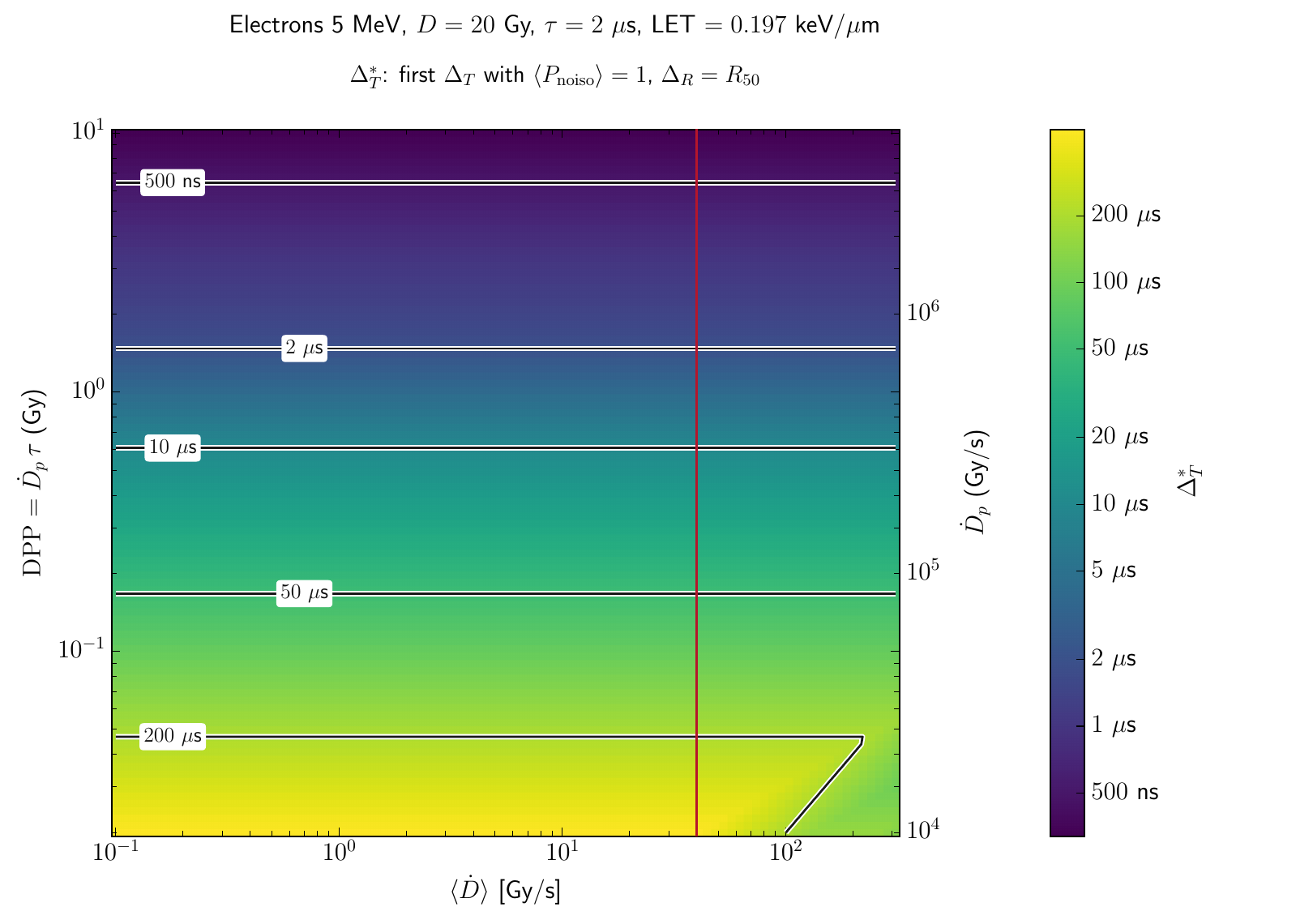}
    \caption{Heatmap for first $\Delta_T$ in irradiation condition of Grilj et al.~\cite{grilj_average_2025} to obtain probability almost one of having a neighbour within the chemical track dimension both for quantiles $50$ and $90$.}
    \label{fig:Dp_vs_avgDR}
\end{figure}

For electrons, the quantity that defines the UHDR regime is the DPP, not the ADR. Figure~\ref{fig:Dp_vs_avgDR} shows, for the irradiation conditions of Grilj et al.~\cite{grilj_average_2025} (5 MeV electrons, $\tau = 2~\mu$s, $D = 20$~Gy), the shortest time separation $\Delta_T^{\ast}$ for which tracks are certainly not isolated ($\langle P_{\rm noiso}\rangle \geq 0.999$), as a function of the ADR and of the DPP. Here $\Delta_R$ is the $R_{90}$ (left) or $R_{50}$ (right) radius the track has reached at that delay. Along each horizontal line the DPP, and therefore the instantaneous dose rate $\dot D_p = \mathrm{DPP}/\tau$, is fixed, and the ADR changes only through the pulse repetition period. The isolines of $\Delta_T^{\ast}$ are horizontal over almost the whole plane: the time scale at which tracks come close is set by the DPP alone. $\Delta_T^{\ast}$ goes from about 10~ns ($R_{90}$) and 0.3~$\mu$s ($R_{50}$) at 10~Gy per pulse to 0.1–0.5~ms at 0.02~Gy per pulse. At low DPP, $\Delta_T^{\ast}$ rises sharply once it exceeds the pulse length: no new tracks are deposited within the pulse, and tracks become close only as they grow by diffusion. Tracks from neighbouring pulses contribute, and the ADR plays a role, only at the lowest DPP and highest ADR (DPP $\lesssim 0.03$~Gy for $R_{90}$, $\lesssim 0.07$~Gy for $R_{50}$). Proximity between tracks is therefore decided within a single pulse, and the ADR has a marginal impact on it.
\label{app:uhdrIC}
%%%
%------------------------
\begin{table}[p]
\centering
\begin{adjustbox}{angle=90}
\begin{minipage}{0.95\textheight}
\caption{Irradiation conditions of Fig.~\ref{fig:stageschem}. Columns $LET$--$T_I$ are the inputs of the Poisson random measure: for (a)--(e), $(D,\langle\dot D\rangle,\dot D_p,\mathrm{PRF})$ are taken from the cited experiments, $T_I=D/\langle\dot D\rangle$, $n_p$ is the integer root of $T_I=t_r(n_p-1)+\tau_p$ with $\tau_p=D/(n_p\dot D_p)$, and $DPP=D/n_p$; for (f)--(h), $(D,DPP,\mathrm{PRF},\tau_p)$ are set and $T_I=t_r(n_p-1)+\tau_p$. The RF microstructure (last three columns) is not included in the calculations; it is given from the literature where available, otherwise as an estimate ($^\dagger$, see notes).}
\label{tab:irrconditions}
\vspace{2pt}
\begin{adjustbox}{max width=\linewidth}
\begin{tabular}{l l l l c c c c c c c c c c c l}
\toprule
 & Accelerator & Beam & Track (MC) & LET & $D$ & $\langle\dot D\rangle$ & $\dot D_p$ & PRF & $\tau_p$ & $n_p$ & $DPP$ & $T_I$ & $f_\mathrm{RF}$ & $t_\mu$ & $\tau_\mu$ \\
 & & & & [keV/\textmu m] & [Gy] & [Gy/s] & [Gy/s] & [Hz] & & & [Gy] & [s] & & & \\
\midrule
\multicolumn{16}{l}{\emph{Macro-pulsed}}\\
(a) & Kinetron linac (Institut Curie) & e$^-$, \qty{4.5}{\mega\electronvolt} & e$^-$, \qty{1}{\mega\electronvolt} & $0.186$ & $10$ & $60$ & $5\times10^{6}$ & $19$ & \qty{0.50}{\micro\second} & $4$ & $2.5$ & $0.167$ & \qty{3}{\giga\hertz} & \qty{333}{\pico\second} & \qtyrange{10}{30}{\pico\second}$^\dagger$ \\
(b) & Mevion synchrocyclotron & p, \qty{70}{\mega\electronvolt} & p, \qty{100}{\mega\electronvolt} & $0.727$ & $10$ & $200$ & $1.6\times10^{4}$ & $648$ & \qty{18.9}{\micro\second} & $33$ & $0.30$ & $0.050$ & $\approx\qty{100}{\mega\hertz}^\dagger$ & $\approx\qty{10}{\nano\second}^\dagger$ & \qtyrange{1}{3}{\nano\second}$^\dagger$ \\
\midrule
\multicolumn{16}{l}{\emph{Quasi-continuous}}\\
(c) & IBA isochronous cyclotron & p, \qty{138}{\mega\electronvolt} & p, \qty{100}{\mega\electronvolt} & $0.727$ & $10$ & $40$ & $40$ & -- & -- & -- & -- & $0.250$ & \qty{106.14}{\mega\hertz} & \qty{9.4}{\nano\second} & $\approx\qty{3}{\nano\second}$ \\
(d) & HIT synchrotron & He, \qty{145.74}{\mega\electronvolt/u} & He, \qty{145}{\mega\electronvolt/u} & $2.2$ & $10$ & $185$ & $185$ & -- & -- & -- & -- & $0.054$ & $\approx\qty{2.3}{\mega\hertz}^\dagger$ & \qtyrange{0.2}{0.4}{\micro\second}$^\dagger$ & coasting$^\dagger$ \\
(e) & HIT synchrotron & C, \qty{280}{\mega\electronvolt/u} & C, \qty{240}{\mega\electronvolt/u} & $14.4$ & $10$ & $70$ & $70$ & -- & -- & -- & -- & $0.143$ & $\approx\qty{3.0}{\mega\hertz}^\dagger$ & \qtyrange{0.2}{0.3}{\micro\second}$^\dagger$ & coasting$^\dagger$ \\
\midrule
\multicolumn{16}{l}{\emph{Idealised laser-driven}}\\
(f) & laser-plasma accelerator & e$^-$ & e$^-$, \qty{1}{\mega\electronvolt} & $0.186$ & $10$ & $11.1$ & $10^{14}$ & $10$ & \qty{10}{\femto\second} & $10$ & $1$ & $0.90$ & \multicolumn{3}{c}{single bunch per shot} \\
(g) & laser-driven ion source & p & p, \qty{100}{\mega\electronvolt} & $0.727$ & $10$ & $1.11$ & $10^{12}$ & $1$ & \qty{1}{\pico\second} & $10$ & $1$ & $9.0$ & \multicolumn{3}{c}{single bunch per shot} \\
(h) & laser-driven ion source & C & C, \qty{240}{\mega\electronvolt/u} & $14.4$ & $1$ & $3.3\times10^{9}$ & $3.3\times10^{9}$ & -- & \qty{300}{\pico\second} & $1$ & $1$ & $3\times10^{-10}$ & \multicolumn{3}{c}{single bunch per shot} \\
\bottomrule
\end{tabular}
\end{adjustbox}

\vspace{4pt}
\footnotesize
\textbf{Sources.}
(a) Favaudon et al.~\cite{favaudon_ultrahigh_2014}, parameters as compiled in Table~1 of Ref.~\cite{Romano22}; S-band (\qty{3}{\giga\hertz}) structure from Ref.~\cite{Farr22}.
(b) Darafsheh et al.~\cite{Darafsheh20}, as compiled in Ref.~\cite{Romano22} (\qtyrange{100}{200}{\gray/\second}, \qtyrange{0.16}{0.32}{\gray} per pulse, \qtyrange{8e3}{16e3}{\gray/\second}, \qty{648}{\hertz}); upper values used.
(c) Patriarca et al.~\cite{patriarca_experimental_2018}, as compiled in Ref.~\cite{Romano22} (\qtyrange{138}{198}{\mega\electronvolt}, \qty{40}{\gray/\second}, \qty{106.14}{\mega\hertz}); bunch length $\approx\qty{3}{\nano\second}$ at \qty{106}{\mega\hertz} for an IBA isochronous cyclotron from Ref.~\cite{vozenin_flash_2024}; \qty{0.8}{\nano\second} every \qty{14}{\nano\second} is reported for the Varian COMET cyclotron~\cite{nesteruk_commissioning_2021}.
(d) Tessonnier et al.~\cite{tessonnier_flash_2021}, as compiled in Ref.~\cite{Romano22}.
(e) Tinganelli et al.~\cite{tinganelli_ultra-high_2022} (single spill extracted in \qtyrange{100}{200}{\milli\second}).
(f) Idealised; pulse length representative of laser-plasma electron accelerators (\qty{10}{\femto\second}, \qty{1}{\hertz} at DRACO~\cite{vozenin_flash_2024}).
(g) Idealised; picosecond-scale proton bunches at the source~\cite{chaudhary_radiobiology_2021}, stretched to sub-ns--ns at the sample by the energy spread~\cite{Romano22}.
(h) Pulse timing after Chaudhary et al.~\cite{chaudhary_cellular_2023}: \qty{1}{\gray} in a single $\approx\qtyrange{400}{500}{\pico\second}$ pulse, $\approx2\times10^{9}$~Gy/s, but at \qty{9.5}{\mega\electronvolt/u}; here combined with the track of \qty{240}{\mega\electronvolt/u} carbon ions.
$^\dagger${\bf Estimates.} (a) bunch length of a few degrees of RF phase in an S-band linac. (b) $f_\mathrm{RF}$ from the proton cyclotron frequency in the $\approx\qty{9}{\tesla}$ field of the synchrocyclotron at extraction, including the relativistic factor (Ref.~\cite{Farr22}: during the extraction pulse the beam has the RF bunch structure of an isochronous cyclotron); bunch length by analogy with (c). (d,e) revolution frequency $\beta c/C$ in the $C\approx\qty{65}{\metre}$ HIT ring (\qty{2.3}{\mega\hertz} for \qty{145.74}{\mega\electronvolt/u} He, \qty{2.95}{\mega\hertz} for \qty{280}{\mega\electronvolt/u} C), giving $t_\mu=1/(h f_\mathrm{rev})$ for harmonic number $h=1$--$2$ if the beam is extracted bunched; in slow extraction the beam is usually debunched (coasting), with intensity fluctuations from kHz to a few MHz~\cite{Farr22}.
\end{minipage}
\end{adjustbox}
\end{table}
%%%
%----------------------

%----------------------
\section{Pile-up of tracks within a detector readout}
\label{app:pileup}
%----------------------
A counting detector records the tracks that cross its sensitive volume as separate events only if they are separated in time by more than its readout time $\tau_r$. Otherwise their energies are summed into a single recorded event (pile-up). The PRM of the main text gives the number of tracks that share a readout. To obtain the recorded energy, a second random variable, the energy deposited by each track, is chained to it.

Consider the slab of thickness $d$ of Eq.~\eqref{eq:track-dose}, crossed perpendicularly, and a sensitive area $a_d$ within it. Track $i$ deposits in the slab a random energy $\varepsilon_i$, and we define its LET as the random variable
\begin{equation}
L_i=\frac{\varepsilon_i}{d},
\label{eq:pu-let}
\end{equation}
with probability density $f_L$. Two averages of $f_L$ are needed. The frequency mean $\bar L_F=\mathbb{E}[L]$ averages over tracks, each counted once. The dose mean $\bar L_D=\mathbb{E}[L^2]/\mathbb{E}[L]$ weights each track by the energy it deposits, and is thus the mean LET of the track that delivers a randomly chosen fraction of the dose. $\bar L_F$ fixes the number of tracks per unit dose (Eq.~\eqref{eq:pu-trackdose}). $\bar L_D$, the analogue of the dose-mean lineal energy of microdosimetry, is dominated by the high-LET tail of $f_L$ and responds to pile-up (Eq.~\eqref {eq:pu-moments}) differently. The density $f_L$ collects every source of spread in the deposited energy: the energy and species of the primaries, energy-loss straggling and $\delta$-ray escape. The fixed LET of the main text is the special case $f_L(L)=\delta(L-\mathrm{LET})$, for which $\bar L_F=\bar L_D=\mathrm{LET}$. For a slab crossed perpendicularly, $L_i$ coincides with the lineal energy, so $f_L$ is the single-event lineal-energy distribution measured by a slab microdosimeter~\cite{magrin_microdosimetry_2018}.

We assume that the LETs of different tracks are independent of one another and of the arrival positions and times. Attaching $L_i$ to each point of $M$ then gives a marked process with mean measure $\nu(\mathrm{d}x,\mathrm{d}t)\,f_L(L)\,\mathrm{d}L$, which by the marking theorem~\cite{LastPenrose2017} is again a PRM, on $E\times\mathbb{R}^+$. The expected energy deposited in the slab is $N\bar L_F d$, so the track--dose relation keeps its form with the frequency-mean LET,
\begin{equation}
N=\frac{\varrho A}{\bar L_F}\,D,
\qquad
\lambda(t)=\frac{\varrho A}{\bar L_F}\,\dot D(t),
\label{eq:pu-trackdose}
\end{equation}
and all results of the main text hold with $\mathrm{LET}\to\bar L_F$.

We consider a self-triggered read-out: a readout starts when a track crosses $a_d$ while the detector is idle, and it sums the energy of all tracks that cross $a_d$ during the following time $\tau_r$. A track crosses $a_d$ with probability $a_d/A$, independently of the others, so the tracks crossing the sensitive area form a PRM of intensity $\lambda_d(t)=(a_d/A)\,\lambda(t)$ (thinning, Appendix~\ref{app:prm}). Whether a readout starts at $t$ depends only on arrivals before $t$, and PRM counts in disjoint time intervals are independent. Hence the number $K$ of additional tracks in a readout started at $t$ is Poisson with mean
\begin{equation}
\mu_r(t)=\int_t^{t+\tau_r}\lambda_d(t')\,\mathrm{d}t' .
\label{eq:pu-mur}
\end{equation}
By the same argument, together with the marking theorem, their LETs are independent with density $f_L$ and independent of $K$. In the notation of Sec.~\ref{sec:irrscales}, $\mu_r$ is the count of the threshold kernel with $\pi\Delta_R^2=a_d$ and a one-sided window of length $\tau_r$. The fraction of tracks that have another track within $\pm\tau_r$, and whose energy therefore cannot be measured individually, is to first order in the occupancy the quantity $\langle P_{\rm niso}\rangle$ of Eq.~\eqref{eq:isolation-probability} with $\Delta_T=\tau_r$.

A readout with $n=1+K$ tracks records the energy $\varepsilon_{\rm rec}=d\sum_{k=0}^{K}L_k$, i.e.\ an apparent LET $L_{\rm rec}=\sum_{k=0}^{K}L_k$. For a readout started at $t$, its density is the Poisson mixture of the convolution powers of $f_L$,
\begin{equation}
f_{\rm rec}(L\,|\,t)=\sum_{k\ge0}e^{-\mu_r(t)}\frac{\mu_r(t)^k}{k!}\,f_L^{*(k+1)}(L),
\qquad
\mathcal{L}_{\rm rec}(s\,|\,t)=\mathcal{L}_L(s)\,\exp\big\{-\mu_r(t)\,[1-\mathcal{L}_L(s)]\big\},
\label{eq:pu-rec}
\end{equation}
where $\mathcal{L}_L$ is the Laplace transform of $f_L$. The spectrum of recorded events is the average of Eq.~\eqref{eq:pu-rec} over the readout start times, weighted by their rate, i.e.\ by $\lambda_d(t)$ times the probability that the detector is idle at $t$. For any distribution of $n$, the frequency- and dose-mean recorded LETs are
\begin{equation}
\bar L_{F,\rm rec}=\mathbb{E}[n]\,\bar L_F,
\qquad
\bar L_{D,\rm rec}=\bar L_D+\bar L_F\,\frac{\mathbb{E}[n(n-1)]}{\mathbb{E}[n]} .
\label{eq:pu-moments}
\end{equation}
Pile-up thus multiplies the frequency mean by the mean number of tracks per readout, and adds to the dose mean a term proportional to the mean number of coincident partners.

\end{document}